\documentclass[journal,twoside,web]{ieeecolor}
\usepackage{generic}
\usepackage{graphicx,xcolor}
\usepackage{amsmath,amssymb,amsfonts}

\usepackage{amsthm}
\usepackage[bb=boondox]{mathalfa}
\usepackage{hyperref}
\usepackage{textcomp}

\renewcommand{\theenumi}{(\roman{enumi})}
\renewcommand{\labelenumi}{\theenumi}

\newtheorem{secthm}{Theorem}[section]
\newtheorem{seccor}[secthm]{Corollary}
\newtheorem{seclem}[secthm]{Lemma}
\newtheorem{secex}[secthm]{Example}

\newtheorem{secdefn}[secthm]{Definition}
\newtheorem{secrem}[secthm]{Remark}
\newtheorem{secasm}[secthm]{Assumption}

\newcommand{\bR} { {\mathbb R}}
\newcommand{\bZ} { {\mathbb Z}}
\newcommand{\0}{\mathbb{0}}
\newcommand{\I}{\mathbb{I}}

\newcommand{\cR} { {\mathcal R}}

\newcommand{\norm}[2][N-1]{\left\|#2\right\|_{[0,#1]}}

\newcommand{\diag}{\operatorname{diag}}

\def\red{\hfill $\lhd$}

\allowdisplaybreaks[4]

\def\BibTeX{{\rm B\kern-.05em{\sc i\kern-.025em b}\kern-.08em
    T\kern-.1667em\lower.7ex\hbox{E}\kern-.125emX}}
\begin{document}
\title{Generalized Incremental Balancing for\\ Recurrent Equilibrium Networks}
\author{Yu Kawano, Fahim Shakib
\thanks{Yu Kawano is with the Graduate School of Advanced Science and Engineering, Hiroshima University, Higashi-Hiroshima 739-8527, Japan (e-mail: ykawano@hiroshima-u.ac.jp). }
\thanks{M. Fahim Shakib is with the Department of Mechanical Engineering, Eindhoven University of Technology, Eindhoven, the Netherlands (e-mail: \texttt{m.f.shakib@tue.nl}).}
}

\maketitle

\begin{abstract}
    In this paper, we develop a generalized incremental balancing framework for the state and activation reduction of recurrent equilibrium networks (RENs), viewed as discrete-time implicit Lur'e systems. Following existing balancing methods, we first introduce notions of generalized incremental controllability and observability Gramians based on incremental quadratic constraints on the static nonlinearities. 
    Because the quadratic constraints are parametrized by multipliers, each generalized incremental Gramian depends on a multiplier, unlike the Gramians in existing frameworks. We obtain each Gramian together with its multiplier by solving a linear matrix inequality, and then exploit the Gramians for state reduction and the associated multipliers for activation reduction. When the static nonlinearities have odd-type structures, we further establish an apriori upper bound on the error induced by each of the two reductions.
\end{abstract}


\newcommand{\bb}[1]{{\color{orange}#1}}






\section{Introduction}

Accurate predictive models of physical and engineered systems tend to be complex for simulation, analysis, and control design, creating a need for low-complexity approximate models that can serve as substitutes. The standard control-theoretic approach to constructing such models is to reduce the dimension of the state of a state-space model, known as model reduction~\cite{ACA:05}. Two well-established methods are balanced truncation and moment matching, both of which have been generalized to nonlinear systems; see, e.g.,~\cite{YK-BB-JMAS-26,SG-AA:26} for comprehensive surveys. For nonlinear systems, however, reducing the state dimension does not always yield a simpler model, since a reduced-order model can be highly nonlinear even when the original model is only mildly so. Quantifying complexity is itself a major subject for general nonlinear systems, as no uniform measure exists. Recently, neural networks have attracted significant attention as a tool for modeling dynamical systems, e.g.,~\cite{LEG-FG-AB-AAT-21,beintema2023deep,MFS-GS-AA:24,MR-RW-IRM:24,MZ-GTT:24,LM-GFT:25,DR-CS-MF-AB:26,FB:26,FG-CM-PME-NvdW:26,JP-TF:26,PP-RW-IRM-FA:26}. Such networks can be represented as interconnections of linear dynamics and static nonlinearities, called activation functions. This structure suggests a natural notion of complexity: 1)~the state dimension of the linear dynamics; 2)~the number of activation functions. 

In this paper, we study the state and activation reduction of recurrent equilibrium networks (RENs)~\cite{MR-RW-IRM:24}, which can be viewed as discrete-time implicit Lur'e systems whose static nonlinearities satisfy incremental quadratic constraints, and can represent a variety of well-known neural network classes, such as deep and recurrent neural networks. Our objective is to develop a balancing theory for both types of reduction, leading to reduced-complexity RENs that preserve the implicit Lur'e system structure, i.e., are again of REN forms. Our main idea is twofold: 1)~for state reduction, we employ generalized notions of Gramians, following the standard procedure of balancing theory, e.g.,~\cite{ACA:05,YK-BB-JMAS-26}; 2)~for activation reduction, we employ incremental multipliers, inspired by their established use in stability or contraction~\cite{WL-JJES:98,FB:26} analysis and control/observer design, e.g.,~\cite{BA-MC:11,AN-MSH-RDB:22,HY-PS-MA:22,MF-MM-GJP:22,MG-VA-ST-DA:23,VC-AG-AD-GR-FB:23,SZ-AC-ST:24,WD-ALB-MF:24,ALB-MF-WD-LZ:25,AG-AVP-YK-FB:26} which treat the multiplier as a feasibility certificate and do not use its value to rank the contribution of individual nonlinearities. In contrast, we interpret the value itself as a quantitative measure of the contribution of each activation function, in the same way that Hankel singular values refine the Lyapunov certificate into a ranking of states.


\subsubsection*{Literature Review}
For nonlinear systems, there are various generalizations of balancing theory, including standard balancing~\cite{JMAS:93}, incremental balancing~\cite{BB-NvdW-JMAS-HN:14}, differential balancing~\cite{YK-JMAS:17,YK-JMAS:21}, and flow balancing~\cite{IEV-WSG:00,IEV-WSG:04}; their relations have been studied in~\cite{YK-BB-JMAS-26,EIV:25,YK-BB-JMAS:25}. Applying these methods is in general computationally challenging. To address this, convex relaxations known as generalized incremental and generalized differential balancing have been proposed~\cite{BB-NVDW-JMAS-HN:13,YK:22}, which additionally provide an error bound for state reduction when the nonlinearities have odd-type structures. However, these methods are for continuous-time explicit systems, whereas RENs are discrete-time implicit systems. Beyond balancing, projection-based order reduction methods have also been developed for nonlinear systems, often targeting specific system classes such as bilinear and port-Hamiltonian systems~\cite{benner2015two,antoulas2016model,chaturantabut2016structure}, or relying on lifting transformations~\cite{kramer2019nonlinear}. However, these approaches do not directly apply to RENs due to their discrete-time and implicit Lur'e structure.

For RENs and related architectures, state reduction has been studied by exploiting their Lur'e structure~\cite{MFS-GS-AA:24,MF-MM-DP:24,MFS:25}. For explicit continuous-time Lur'e systems,~\cite{NvdW-BB-MFS-LALJ-LP-GS-RHBF:25} provides an apriori error bound for state reduction based on the small-gain theorem while preserving the explicit Lur'e structure. For state reduction of RENs,~\cite{MFS:25} fixes one projection matrix to preserve contraction and updates the other for $H_2$-optimality. For deep structured state-space models,~\cite{MF-MM-DP:24} applies linear balanced truncation to the linear recurrent units together with modal $\ell_1$ and Hankel nuclear norm regularization during training. In~\cite{MFS-GS-AA:24}, data-driven moment matching yields a closed-form family of continuous-time RENs fitting the steady-state response. 

Activation reduction has been studied in~\cite{YCC-KG:99,TY-KF-YE:24,RD-MCT-SRD:24}. In~\cite{YCC-KG:99}, each nonlinearity is attached to each state for the repeated nonlinearity, and thus removing a nonlinearity is equivalent to a removing state. Rather than truncating, \cite{RD-MCT-SRD:24} synthesizes a smaller static network directly from a semidefinite program that minimizes a worst-case approximation error, handling the activations by multipliers. Since the network is static, removing a nonlinearity again amounts to removing a state. In contract, the implicit structure of RENs decouples the state from the nonlinearity channel, which is what makes activation reduction a problem separate from state reduction. 

For continuous-time explicit RENs,~\cite{TY-KF-YE:24} studies activation reduction by ranking the activation functions. The main objective there is stability preservation rather than approximation, and the ranking depends only on the local weights, not on how the surrounding dynamics amplify each channel. Reducing the number of neurons is also a long-standing topic in machine learning, where weights or entire units are removed according to a saliency measure~\cite{YL-JD-SS:90}, and accuracy is subsequently recovered by retraining; see, e.g.,~\cite{TH-DA-TBN-ND-AP:21} for a survey. Such saliency measures are typically data driven. Viewing the activation outputs as internal inputs, activation reduction is related to input redundancy, i.e., the existence of input directions invisible from the output~\cite{JK-JFT:21}. Instead of testing exact invisibility, we quantify the contribution of each channel. In summary, a theoretical framework simultaneously handling the state and activation reduction for (implicit) RENs is still missing.


\subsubsection*{Contribution}
In this paper, we provide a unified framework for the state and activation reduction of RENs within the setting of generalized incremental balancing. Since RENs are in general implicit systems, we first give a condition for well-posedness that contains the condition of~\cite{MR-RW-IRM:24} for $[0,1]$-slope-restricted nonlinearities as a special case. We then introduce notions of generalized incremental controllability and observability Gramians for RENs, which correspond to special cases of robust RENs~\cite{MR-RW-IRM:24} for the $[0,1]$-slope-restricted nonlinearities. Differently from the continuous-time explicit case~\cite{BB-NVDW-JMAS-HN:13}, each generalized incremental Gramian depends on an incremental multiplier, as in the aforementioned stability analysis and controller/observer design. A pair consisting of a generalized incremental Gramian and its multiplier can be obtained by solving a linear matrix inequality. 

Using these Gramians, we study state reduction following the aforementioned balancing methods; the proposed method preserves both the Gramians and the multipliers. For activation reduction, in contrast, we use the associated incremental multipliers, and again the proposed method preserves the Gramians and the multipliers. If the original REN is well-posed, so is every state-reduced REN. The same does not hold for activation reduction in general. If, however, the original REN satisfies the proposed well-definedness condition, then every activation-reduced REN is well-posed as well. Moreover, when the nonlinearities have odd-type structures, we derive an upper bound on the reduction error for both state and activation reduction, which justifies removing the states corresponding to smaller Hankel-singular-type values and the activation functions corresponding to smaller ratios of the multipliers.


\subsubsection*{Organization}
The remainder of this paper is organized as follows. Section~\ref{sec:REN} describes a state-space representation of RENs and gives a sufficient condition for well-posedness. Section~\ref{sec:GIG} introduces the notion of generalized incremental Gramians, which are applied to state reduction in Section~\ref{sec:sr} and to activation reduction in Section~\ref{sec:ar}. Both reductions are illustrated with a numerical example. Section~\ref{sec:cnc} concludes the paper. Most proofs are given in the Appendix.


\subsubsection*{Notation}
The sets of real numbers, non-negative real numbers, and non-negative integers are denoted by~$\bR$, $\bR_{\ge 0}$, and~$\bZ_{\ge 0}$, respectively. The~$n$~component vector and~$n \times m$ matrix whose components are all zero are denoted by~$\0_n$ and~$\0_{n \times m}$, respectively. The diagonal matrix whose~$i$th diagonal component is the~$i$th component of a vector~$x \in \bR^n$ is denoted by~$\diag(x)$. The~$n \times n$~identity matrix is denoted by~$\I_n$. For a symmetric matrix, $\star$ denotes the symmetric term.
For~$X, Y \in \bR^{n \times n}$, $X \succ Y$ (resp. $X \succeq Y$) means that~$X-Y$ is symmetric and positive (resp.\ semi) definite. The vector Euclidean norm and its induced matrix norm are denoted by~$| \cdot |$. The vector Euclidean norm weighted by~$X \succ \0_{n \times n}$ is denoted by~$|x|_X := \sqrt{x^\top X x}$. By abuse of notation, we use~$|x|_X$ whenever $x^\top X x \ge 0$ even if~$X \not \succ \0_{n \times n}$. For a signal~$u: \bZ_{\ge 0} \to \bR^m$ and~$t \in \bZ_{\ge 0}$, its truncated~$\ell_2$-norm weighted by~$\ell \in [0, 1)$ is denoted by~$\|u\|_{\ell, [0,t]} := (\sum_{k=0}^t \ell^{2(t-k)} |u(k)|^2)^{1/2}$. If~$\ell =1$, this is simply denoted by~$\|u\|_{[0,t]}$.


\section{Recurrent Equilibrium Networks}\label{sec:REN}
In this section, we describe the state-space model of the recurrent equilibrium network (REN), studied in this paper. This model involves an implicit algebraic equation, which raises the issue of well-posedness. We therefore provide a sufficient condition ensuring that the REN is well-posed.

\subsection{State-Space Models}
Consider the following REN:
\begin{align}\label{eq:REN}
    \left\{\begin{aligned}
        \begin{bmatrix}
            x^+ \\ v \\ y
        \end{bmatrix}
        &=
        \begin{bmatrix}
            A & B^w & B^u \\ 
            C^v & D^{v,w} & D^{v,u} \\ 
            C^y & D^{y,w} & D^{y,u}
        \end{bmatrix}
        \begin{bmatrix}
            x \\ w \\ u
        \end{bmatrix},\\
        w &= \Phi (v),
        \end{aligned}\right.
\end{align}
where~$x \in \bR^n$, $u \in \bR^m$, $y \in \bR^p$, and~$w,v \in \bR^q$. For clarity of exposition, we omit the bias terms from the REN; the extension to the biased case will be discussed in Section~\ref{sec:bias}.

Throughout this paper, we consider static nonlinearities~$\Phi: \bR^q \to \bR^q$ satisfying the following assumption.

\begin{secasm}[Diagonal Static Nonlinearity]\label{asm:mlp}
    Suppose that
    \begin{enumerate}
        \item \label{item1:mlp} $\Phi: \bR^q \to \bR^q$ is continuous and diagonal, i.e.,~$\Phi(v) = [\begin{matrix}
            \varphi_1(v_1) & \cdots & \varphi_q(v_q)
        \end{matrix}]^\top$;

        \item \label{item2:mlp}  $\varphi_i(0) = 0$ for all~$i=1,\dots,q$;

        \item \label{item3:mlp} for each~$\varphi_i:\bR \to \bR$, $i=1,\dots,q$, there exists a non-zero symmetric~$M_i \in \bR^{2 \times 2}$ such that
        \begin{align}\label{eq:mlp}
            &\left|\begin{bmatrix}
                v_i - v'_i \\ \varphi_i(v_i) - \varphi_i(v'_i)
            \end{bmatrix}\right|_{M_i}^2
            \ge 0, \\
            &\qquad
            M_i :=
            \begin{bmatrix}
                M_{i,(1,1)} & M_{i,(1,2)} \\
                \star & M_{i,(2,2)}
            \end{bmatrix}
            \nonumber
        \end{align}
        for all~$v_i,v'_i \in \bR$.
        \red
    \end{enumerate}
\end{secasm}

Throughout this paper, each~$\varphi_i$ is referred to as an \emph{activation function}. Item~\ref{item3:mlp} of Assumption~\ref{asm:mlp} is the incremental quadratic constraint for the static nonlinearity~$\varphi_i(v_i)$, and $M_i$ is called the incremental multiplier matrix; see, e.g.,~\cite{BA-MC:11,MF-MM-GJP:22} and~\cite[Section~3.7]{FB:26}. 

For the subsequent analysis, we consider the sum of the inequalities in~\eqref{eq:mlp} weighted by the multipliers~$\lambda \in \bR_{\ge 0}^{q}$. Namely, define~$M:\bR_{\ge 0}^q \to \bR^{2q \times 2q}$ by
\begin{align}\label{eq:M}
    M(\lambda) := 
    \begin{bmatrix}
        M_{(1,1)} {\rm diag}(\lambda) & M_{(1,2)} {\rm diag}(\lambda) \\
        \star & M_{(2,2)} {\rm diag}(\lambda)
    \end{bmatrix}, 
\end{align}
where~$M_{(j,k)} = {\rm diag}(M_{1,(j,k)},\dots,M_{q,(j,k)})$, $j,k=1,2$. Also, define two matrices:
\begin{align}
    N^u &:=
    \begin{bmatrix}
        C^v & D^{v,w} & D^{v,u}\\ 
        \0_{q \times n} & \I_q & \0_{q \times m} 
    \end{bmatrix} \in \bR^{2q \times (n+q+m)},
    \label{eq:Nu}\\
    N^y&:=
    \begin{bmatrix}
        C^v & D^{v,w} \\ 
        \0_{q \times n} & \I_q
    \end{bmatrix} \in \bR^{2q \times (n+q)}.
    \label{eq:Ny}
\end{align}





Under Assumption~\ref{asm:mlp}, we have
\begin{align}\label{eq:con-mlp}
    &\left|N^u \begin{bmatrix}
        x - x' \\ \Phi(v) - \Phi(v') \\ u - u'
    \end{bmatrix}\right|_{M(\lambda) }^2 \nonumber\\
    &\overset{\makebox[0pt]{\footnotesize\eqref{eq:REN},\eqref{eq:Nu}}}{=}\,\,
    \left|\begin{bmatrix} 
        v - v' \\ \Phi(v) - \Phi(v') 
    \end{bmatrix}\right|_{M(\lambda)}^2 
    \nonumber\\
    &\overset{\makebox[0pt]{\footnotesize\eqref{eq:M}}}{=}
    \sum_{i=1}^q \lambda_i
    \left|\begin{bmatrix} 
        v_i - v'_i \\ \varphi_i(v_i) - \varphi_i(v'_i)
    \end{bmatrix}\right|_{M_i}^2
    \overset{\makebox[0pt]{\footnotesize\eqref{eq:mlp}}}{\ge} 0
\end{align}
for all~$(x,u), (x',u') \in \bR^n \times \bR^m$, where~$v, v' \in \bR^q$ are consistent with~\eqref{eq:REN} under the well-definedness assumption detailed in the next subsection. In particular when~$u'=u$,
\begin{align}\label{eq:ob-mlp}
    \left| N^y
    \begin{bmatrix}
        x - x' \\ \Phi(v) - \Phi(v')
    \end{bmatrix}\right|_{M(\lambda)}^2
    \ge 0
\end{align}
for all~$x, x' \in \bR^n$ and~$u \in \bR^m$.


\subsection{Well-Posedness}
In this paper, we assume that the REN~\eqref{eq:REN} is \emph{well-posed}. 

\begin{secdefn}[Well-Posedness]
    The REN is said to be \emph{well-posed} if for each~$(x,u) \in \bR^n \times \bR^m$, the algebraic equation:\
    \begin{align}\label{eq:w}
        w = \Phi(C^v x + D^{v,w} w + D^{v,u} u)    
    \end{align}
    has a unique solution~$w^*(x,u) \in \bR^q$.
    \red
\end{secdefn}

The well-posedness assumption implies that
\begin{align}\label{eq1:v}
    v^*(x,u) := C^v x + D^{v,w} w^*(x,u) + D^{v,u} u
\end{align}
satisfies
\begin{align}\label{eq2:v}
    w^*(x,u) = \Phi (v^*(x,u)).
\end{align}

Below, we provide a sufficient condition for well-posedness.

\begin{secthm}[Well-Posedness]\label{thm:wp}
    For the REN~\eqref{eq:REN}, suppose that Assumption~\ref{asm:mlp} holds. If there exists a multiplier~$\lambda \in \bR_{\ge 0}^q$ such that
    \begin{align}\label{eq:wp}
        \begin{bmatrix} D^{v,w} \\ \I_q \end{bmatrix}^\top
        M(\lambda)
        \begin{bmatrix} D^{v,w} \\ \I_q \end{bmatrix}
        \prec \0_{q \times q},
    \end{align}
    then the REN is well-posed, and the unique solution~$w^* (x,u)$ to~\eqref{eq:w} is continuous in~$(x,u) \in \bR^n \times \bR^m$. Moreover, if~$\Phi (v)$ is Lipschitz in~$v \in \bR^q$, then~$w^* (x,u)$ is Lipschitz in~$(x,u) \in \bR^n \times \bR^m$.
\end{secthm}

\begin{proof}
    The proof is in Appendix~\ref{pf:wp}.
\end{proof}

Theorem~\ref{thm:wp} contains~\cite[(12)]{MR-RW-IRM:24} for [0,1]-slope-restricted nonlinearities as shown below. 

\begin{secex}[{$[0,1]$}-Slope-Restricted Nonlinearity]\label{ex:slope}
    Let~$M_{i,(1,1)}=0$,~$M_{i,(1,2)}=1/2$, and~$M_{i,(2,2)}=-1$ for all~$i=1,\dots,q$. For instance, a standard activation function~$\varphi_i(v_i) = \tanh (v_i)$ satisfies~\eqref{eq:mlp} for this~$M_i$.

    In this case,~\eqref{eq:wp} reduces to
    \begin{align*}
        2 {\rm diag}(\lambda) - {\rm diag}(\lambda) D^{v,w} 
            -  {D^{v,w}}^\top {\rm diag}(\lambda) \succ \0_{q \times q},
    \end{align*}
    which recovers~\cite[(12)]{MR-RW-IRM:24} and forces~$\lambda_i >0$ for all~$i=1,\dots,q$ because~$\lambda_i = 0$ makes the~$i$th diagonal entry of the left-hand side vanish. We also show that~$w^*(x,u)$ is Lipschitz. By~\eqref{eq:mlp},
    \begin{align*}
        (\varphi_i(v_i) - \varphi_i(v'_i))^2
        &\le |v_i - v'_i| \, |\varphi_i(v_i) - \varphi_i(v'_i)|.
    \end{align*}
    This implies each~$\varphi_i(v_i)$ is $1$-Lipschitz, and hence so is~$\Phi(v)$ by diagonality (item~\ref{item1:mlp} of Assumption~\ref{asm:mlp}). According to Theorem~\ref{thm:wp}, $w^*(x,u)$ is Lipschitz.
    \red
\end{secex}


\section{Generalized Incremental Gramians}\label{sec:GIG}
In this section, we introduce incremental generalized controllability and observability Gramians, defined as solutions to linear matrix inequalities (LMIs). They correspond to special cases of the robust REN~\cite{MR-RW-IRM:24} for $[0,1]$-slope-restricted nonlinearities. In contrast to standard Gramians~\cite{ACA:05} and their generalizations, e.g.,~\cite{BB-NVDW-JMAS-HN:13,YK:22,HS:10}, the proposed ones depend on multipliers. In the following sections, these Gramians serve to reduce the state dimension, while the multipliers serve to reduce the number of activation functions.


\subsection{Generalized Incremental Controllability Gramian}
Given~$\ell_X \in [0, 1]$, consider the following LMI with respect to~$X \succ \0_{n \times n}$ and~$\lambda_X \in \bR_{\ge 0}^q$:
\begin{align}\label{eq:gcon}
    &\begin{bmatrix} A & B^w & B^u \end{bmatrix}^\top
    X 
    \begin{bmatrix} A & B^w & B^u \end{bmatrix}
        - \diag(\ell_X^2 X, \0_{q \times q}, \I_m)
    \nonumber\\
    &\; 
    \preceq - {N^u}^\top M(\lambda_X) N^u,
\end{align}
where $M(\lambda)$ and~$N^u$ are defined in~\eqref{eq:M} and~\eqref{eq:Nu}. 

If this LMI is feasible for the REN~\eqref{eq:REN}, then we call~$X$ an \emph{inverse generalized incremental controllability Gramian} (IGICG) with multiplier~$\lambda_X$ and factor~$\ell_X$. The name ``inverse'' comes from the fact that, in the linear case, $X$ corresponds to the inverse of a generalized controllability Gramian~\cite{HS:10}.

\begin{secrem}[Well-Posedness and IGICG]
    From~\eqref{eq:Nu} and~\eqref{eq:gcon}, we have
    \begin{align*}
        \begin{bmatrix} D^{v,w} \\ \I_q \end{bmatrix}^\top
        M(\lambda_X)
        \begin{bmatrix} D^{v,w} \\ \I_q \end{bmatrix}
        \preceq -{B^w}^\top X B^w.
    \end{align*}
    If~\eqref{eq:gcon} is strict or if~$-{B^w}^\top X B^w \prec \0_{q \times q}$, then the REN~\eqref{eq:REN} is well-posed by Theorem~\ref{thm:wp}.
    \red
\end{secrem}

If the REN~\eqref{eq:REN} admits an IGICG, then the REN has the following incremental input-to-state stability.

\begin{secthm}[Generalized Incremental Controllability Gramian]\label{thm:gcon}
    Consider the REN~\eqref{eq:REN} which is well-posed and satisfies Assumption~\ref{asm:mlp}. If the REN admits an IGICG~$X \succ \0_{n \times n}$ with multiplier~$\lambda_X \in \bR_{\ge 0}^q$ and factor~$\ell_X \in [0, 1]$, then we have
    \begin{align}\label{eq:ISS}
        | x^+ - x'^+ |_X^2 \le \ell_X^2 | x - x' |_X^2 + | u - u' |^2
    \end{align}
    for all~$(x,u), (x',u') \in \bR^n \times \bR^m$.
\end{secthm}
\begin{proof}
    Compute
    \begin{align*}
        &| x^+ - x'^+ |_X^2 - \ell_X^2 | x - x' |_X^2 - | u - u' |^2 \\
        &\overset{\eqref{eq:REN}}{=} 
        \left|\begin{bmatrix} A & B^w & B^u \end{bmatrix}
         \begin{bmatrix}
            x - x' \\ \Phi(v) - \Phi(v') \\ u - u'
        \end{bmatrix}\right|_X^2
        \nonumber\\
        &\qquad 
        - \left|\begin{bmatrix}
            x - x' \\ \Phi(v) - \Phi(v') \\ u - u'
        \end{bmatrix}\right|_{\diag(\ell_X^2 X, \0_{q \times q}, \I_m)}^2
        \\
        &\overset{\eqref{eq:gcon}}{\le}
        - \left| N^u
        \begin{bmatrix}
            x - x' \\ \Phi(v) - \Phi(v') \\ u - u'
        \end{bmatrix}\right|_{M(\lambda_X)}^2
        \overset{\eqref{eq:con-mlp}}{\le} 0,
    \end{align*}
    which implies~\eqref{eq:ISS}. 
\end{proof}

If the inequality is strict, \eqref{eq:gcon} is the LMI for the robust REN~\cite[Theorem 1]{MR-RW-IRM:24} with~$Q=\0_{p \times p}$ and~$S=\0_{m \times p}$, when the nonlinearities are slope restricted in~$[0,1]$ as in Example~\ref{ex:slope}. Moreover, the contracting REN always admits an IGICG as shown below.

\begin{secex}[IGICG of contracting REN]
    The LMI for the contracting REN~\cite[Theorem 1]{MR-RW-IRM:24} can be extended to arbitrary~$M(\lambda)$ in~\eqref{eq:M} as follows:
    \begin{align}\label{eq:cREN}
        Q
        &:= - \begin{bmatrix} A & B^w \end{bmatrix}^\top
        P 
        \begin{bmatrix} A & B^w \end{bmatrix}
        + \diag(\ell^2 P, \0_{q \times q}) \nonumber\\
        &\qquad - {N^y}^\top M(\lambda) N^y 
        \succ \0_{(n+q) \times (n+q)},
    \end{align}
    where~$\ell \in [0, 1)$.
    Define
    \begin{align*}
        N_{1,2}^u 
        &:= -{N^y}^\top M(\lambda) 
            \begin{bmatrix} D^{v,u} \\ \0_{q \times m} \end{bmatrix}
            - \begin{bmatrix} A & {B^w} \end{bmatrix}^\top P B^u\\
        N_{2,2}^u
        &= - \begin{bmatrix} D^{v,u} \\ \0_{q \times m} \end{bmatrix}^\top 
            M(\lambda) \begin{bmatrix} D^{v,u} \\ \0_{q \times m} \end{bmatrix}
            - {B^u}^\top P B^u.
    \end{align*}
    There exists a sufficiently large~$\gamma > 0$ such that $\gamma \I_m + N_{2,2}^u \succ \0_{m \times m}$ and 
    \begin{align*}
        Q - N_{1,2}^u (\gamma \I_m + N_{2,2}^u )^{-1} {N_{1,2}^u}^\top  \succ \0_{(n+q) \times (n+q)}.
    \end{align*}
    By the Schur complement, this is equivalent to
    \begin{align*}
        &-\begin{bmatrix} A & B^w & B^u \end{bmatrix}^\top
        P 
        \begin{bmatrix} A & B^w & B^u \end{bmatrix}
        - \diag(\ell^2 P, \0_{q \times q}, \gamma \I_m) \\
        &\; + {N^u}^\top M(\lambda) N^u
        \succ \0_{(n+q+m) \times (n+q+m)}.
    \end{align*}
    Since~$M(\lambda)$ in~\eqref{eq:M} is linear in~$\lambda$, $X = P/\gamma$, $\lambda_X = \lambda/\gamma$, and~$\ell_X = \ell$ satisfy~\eqref{eq:gcon}. 

    When a REN is learned, the pair of~$P$ and~$\lambda$ are obtained by-products. Thus, we can use the pair as an IGICG after scaling by~$\gamma$ instead of solving~\eqref{eq:gcon}. 
    \red
\end{secex}



\subsection{Generalized Incremental Observability Gramian}
Given~$\ell_Y \in [0, 1]$, consider the following LMI with respect to~$Y \succ \0_{n \times n}$ and~$\lambda_Y \in \bR_{\ge 0}^q$:
\begin{align}\label{eq:gob}
    &\begin{bmatrix} A & B^w \end{bmatrix}^\top
    Y    
    \begin{bmatrix} A & B^w \end{bmatrix}
        - \diag(\ell_Y^2 Y, \0_{q \times q})
    \nonumber\\
    &\; + \begin{bmatrix} C^y & D^{y,w} \end{bmatrix}^\top 
            \begin{bmatrix} C^y & D^{y,w} \end{bmatrix}
    \preceq 
        - {N^y}^\top M(\lambda_Y) N^y,
\end{align}
where~$M(\lambda)$ and~$N^y$ are defined in~\eqref{eq:M} and~\eqref{eq:Ny}. 

If this LMI is feasible for the REN~\eqref{eq:REN}, then we call~$Y$ a \emph{generalized incremental observability Gramian} (GIOG) with multiplier~$\lambda_Y$ and factor~$\ell_Y$. In the linear case, $Y$ becomes a generalized observability Gramian~\cite{HS:10}.

\begin{secrem}[Well-Posedness and GIOG]
    From~\eqref{eq:Ny} and~\eqref{eq:gob}, we have
    \begin{align*}
        \begin{bmatrix} D^{v,w} \\ \I_q \end{bmatrix}^\top
        M(\lambda_Y)
        \begin{bmatrix} D^{v,w} \\ \I_q \end{bmatrix}
        \preceq - {B^w}^\top Y B^w - {D^{y,w}}^\top D^{y,w}.
    \end{align*}
    If~\eqref{eq:gob} is strict or if~$-{B^w}^\top Y B^w - {D^{y,w}}^\top D^{y,w} \prec \0_{q \times q}$, then the REN~\eqref{eq:REN} is well-posed by Theorem~\ref{thm:wp}.
    \red
\end{secrem}

Analogous to the IGICG, if the REN~\eqref{eq:REN} admits a GIOG, then the REN has the following incremental stability.

\begin{secthm}[Generalized Incremental Observability Gramian]\label{thm:gob}
    Consider the REN~\eqref{eq:REN} which is well-posed and satisfies Assumption~\ref{asm:mlp}. If the REN admits a GIOG~$Y \succ \0_{n \times n}$ with multiplier~$\lambda_Y \in \bR_{\ge 0}^q$ and factor~$\ell_Y \in [0, 1]$, then we have
    \begin{align}\label{eq:IOS}
        |x^+ - x'^+|_Y^2 \le \ell_Y^2 |x - x'|_Y^2 - |y - y'|^2
    \end{align}
    for all~$x, x' \in \bR^n$ and~$u' = u \in \bR^m$.
\end{secthm}
\begin{proof}
    The proof is similar to that of Theorem~\ref{thm:gcon}.
\end{proof}

If the inequality is strict, \eqref{eq:gob} is the LMI for the robust REN~\cite[Theorem 1]{MR-RW-IRM:24} with~$S=\0_{m \times p}$ and~$R=\0_{m \times m}$, when the nonlinearities are slope restricted in~$[0,1]$ as in Example~\ref{ex:slope}. Similarly to the IGICG, the contracting REN always admits an GIOG as shown below.

\begin{secex}[GIOG of contracting REN]
    From~\eqref{eq:cREN}, there exists a sufficiently small~$\gamma > 0$ such that 
    \begin{align*}
        Q
            - \gamma \begin{bmatrix} C^y & D^{y,w} \end{bmatrix}^\top
            \begin{bmatrix} C^y & D^{y,w} \end{bmatrix}
        \succ \0_{(n+q) \times (n+q)}.
    \end{align*}
    Since~$M(\lambda)$ in~\eqref{eq:M} is linear in~$\lambda$, $Y = P/\gamma$, $\lambda_Y = \lambda/\gamma$ and~$\ell_Y = \ell$ satisfy~\eqref{eq:gob}. Thus, as for an IGICG, the pair~$P$ and~$\lambda$ (after scaling) also serves as a GIOG. As will become clear below, however setting both~$X=Y = P/\gamma$ and~$\lambda_X = \lambda_Y = \lambda/\gamma$ is not useful for state or activation reduction. Instead, the pair should be used either for an IGICG or a GIOG. In this case, the scaling does not change the relative importance of the states and activation functions.
    \red
\end{secex}


\section{State Reduction}\label{sec:sr}
In this section, we use an IGICG and a GIOG to reduce the dimension of the state, following standard arguments from balancing theory, e.g.,~\cite{ACA:05,BB-NVDW-JMAS-HN:13,YK:22,HS:10}. We first show that state reduction in suitable coordinates, called \emph{generalized incrementally balanced coordinates}, preserves an IGICG and a GIOG. We then analyze the output error for identical inputs, under an additional odd-type assumption on the activation functions, inspired by generalized increment/differential balancing for (non-implicit) continuous-time systems~\cite{BB-NVDW-JMAS-HN:13,YK:22}. Finally, we discuss how our approach extends to the REN with bias terms.


\subsection{Generalized Incremental Balanced Truncation}\label{S:balred}

We apply a change of coordinates~$x = T z$ to the REN~\eqref{eq:REN}. In the $z$-coordinates, IGICG~$X$ and GIOG~$Y$ become~$T^\top X T$ and~$T^\top Y T$, respectively. Note that well-posedness is a coordinate-free property. Also, multipliers~$\lambda_X$ and~$\lambda_Y$ and factors~$\ell_X$ and~$\ell_Y$ are independent of the coordinates.

For~$X, Y \succ \0_{n \times n}$, there always exists non-singular~$T \in \bR^{n \times n}$ such that
\begin{subequations}\label{eq:gbal}
    \begin{align}
        &T^\top X T = \I_n, \quad
        T^\top Y T = \Sigma 
        := \diag(\sigma_1^2 \I_{i_1},\dots,\sigma_g^2 \I_{i_g}), 
        \nonumber\\
        &\qquad \qquad \qquad \sigma_j > \sigma_{j+1} > 0, \quad j = 1,\dots, g-1,
    \end{align}
\end{subequations}
where~$i_1+\cdots +i_g=n$. Such coordinates are called \emph{generalized incrementally balanced}. From balancing theory, it is expected that if, for some $s<g$,~$\sigma_s \gg \sigma_{s+1}$ holds, the components of~$z$ corresponding to~$\sigma_1,\dots,\sigma_s$ are more important than the remaining components to capture input-output behavior. 

We now truncate the state. Suppose that the $x$-coordinates are already generalized incrementally balanced, i.e.,~\eqref{eq:gbal} holds for~$T = \I_n$. We divide the state into two~$x = [\begin{matrix}x_a^\top & x_b^\top\end{matrix}]^\top$, where~$x_a \in \bR^r$ and~$r=i_1+\cdots +i_s$. Accordingly, we divide an IGICG and a GIOG into
\begin{align}\label{eq:XY}
    X = \diag(X_a, X_b), \quad 
    Y = \diag(Y_a, Y_b),
\end{align}
and also~$(A, B^w, B^u, C^v, C^y)$ into
\begin{align}\label{eq:mat-sr}
    A &= \begin{bmatrix}A_a & A_{a,b} \\ A_{b,a} & A_b\end{bmatrix}, &
    B^w &= \begin{bmatrix}B^w_a \\ B^w_b\end{bmatrix}, \quad
    B^u = \begin{bmatrix}B^u_a \\ B^u_b\end{bmatrix}, 
    \nonumber\\
    C^v &= \begin{bmatrix}C^v_a & C^v_b\end{bmatrix}, &
    C^y &= \begin{bmatrix}C^y_a & C^y_b\end{bmatrix}.
\end{align}

Truncating~$x_b$ yields the following state-reduced REN:
\begin{align}\label{eq:REN-sr}
    \left\{\begin{aligned}
        \begin{bmatrix}
            x_{\rm sr}^+ \\ v_{\rm sr} \\ y_{\rm sr}
        \end{bmatrix}
        &=
        \begin{bmatrix}
            A_a & B^w_a & B^u_a \\ 
            C^v_a & D^{v,w} & D^{v,u} \\ 
            C^y_a & D^{y,w} & D^{y,u}
        \end{bmatrix}
        \begin{bmatrix}
            x_{\rm sr} \\ w_{\rm sr} \\ u
        \end{bmatrix},\\
        w_{\rm sr} &= \Phi (v_{\rm sr}).
    \end{aligned}\right.
\end{align}
This procedure is referred to as \emph{generalized incremental balanced truncation}. It is worth emphasizing that from~$C^v_a x_a = C^v [\begin{matrix}x_a^\top & \0_{n-r}^\top\end{matrix}]^\top$, if the REN~\eqref{eq:REN} is well-posed, then its state-reduced REN~\eqref{eq:REN-sr} is also well-posed.

We below show that~$X_a$ and~$Y_a$ are an IGICG and a GIOG of the state-reduced REN~\eqref{eq:REN-sr}, respectively.

\begin{secthm}[Gramian Preservation under State Reduction]\label{thm:GIG-sr}
    Under Assumption~\ref{asm:mlp}, suppose that the REN~\eqref{eq:REN} admits
    \begin{enumerate}
        \item an IGICG~$X \succ \0_{n \times n}$ with multiplier~$\lambda_X \in \bR_{\ge 0}^q$ and factor~$\ell_X \in [0, 1]$;

        \item a GIOG~$Y \succ \0_{n \times n}$ with multiplier~$\lambda_Y \in \bR_{\ge 0}^q$ and factor~$\ell_Y \in [0, 1]$.
    \end{enumerate}
    If~$X$ and~$Y$ are in the form of~\eqref{eq:XY}, then for the state-reduced REN~\eqref{eq:REN-sr},
    \begin{enumerate}\renewcommand{\labelenumi}{(\Roman{enumi})}
        \item $X_a$ is an IGICG with multiplier~$\lambda_X$ and factor~$\ell_X$;

        \item $Y_a$ is a GIOG with multiplier~$\lambda_Y$ and factor~$\ell_Y$.
    \end{enumerate}
\end{secthm}

\begin{proof}
    The proof is in Appendix~\ref{pf:GIG-sr}.
\end{proof}

Theorem~\ref{thm:GIG-sr} implies that the state-reduced REN~\eqref{eq:REN-sr} also satisfies~\eqref{eq:ISS} and~\eqref{eq:IOS}. Thus, these stability properties are preserved under state reduction by generalized incremental balanced truncation.


\subsection{State-Reduction Error}

To derive an error bound between the REN~\eqref{eq:REN} and its state-reduced REN~\eqref{eq:REN-sr}, we introduce the following additional assumption on the nonlinearity.

\begin{secasm}[Diagonal Static Odd-Type Nonlinearity]\label{asm:mlp-odd}
    Suppose that
    \begin{enumerate}
        \item $\Phi: \bR^q \to \bR^q$ is continuous and diagonal, i.e.,~$\Phi(v) = [\begin{matrix}
            \varphi_1(v_1) & \cdots & \varphi_q(v_q)
        \end{matrix}]^\top$;

        \item $\varphi_i(0) = 0$ for all~$i=1,\dots,q$;

        \item for each~$\varphi_i:\bR \to \bR$, $i=1,\dots,q$, there exists a non-zero symmetric~$\overline{M}_i \in \bR^{2 \times 2}$ such that
        \begin{align}\label{eq:mlp-odd}
            \left|\begin{bmatrix}
                v_i + v'_i \\ \varphi_i(v_i) + \varphi_i(v'_i)
            \end{bmatrix}\right|_{\overline{M}_i}^2
            \ge 0
        \end{align}
        for all~$v_i,v'_i \in \bR$.
        \red
    \end{enumerate}
\end{secasm}

Similarly to~\eqref{eq:con-mlp}, the weighted sum of~\eqref{eq:mlp-odd} can be rewritten as
\begin{align}\label{eq:con-mlp-odd}
    \left| N^u
    \begin{bmatrix}
        x + x' \\ \Phi(v) + \Phi(v') \\ u + u'
    \end{bmatrix}\right|_{\overline{M}(\lambda)}^2
    &=
    \sum_{i=1}^q \lambda_i 
    \left|
    \begin{bmatrix} 
        v_i + v'_i \\ \varphi_i(v_i) + \varphi_i(v'_i)
    \end{bmatrix}\right|_{\overline{M}_i}^2 \nonumber\\
    &\ge 0
\end{align}
for all~$(x,u), (x',u') \in \bR^n \times \bR^m$, where $v, v' \in \bR^q$ are consistent with~\eqref{eq:REN}, and~$\overline{M}(\lambda)$ is defined analogously to~\eqref{eq:M}. If~$\varphi_i (v_i)$ is an odd function, i.e., $\varphi_i(v_i) = - \varphi_i(-v_i)$, then~\eqref{eq:mlp} and~\eqref{eq:mlp-odd} are equivalent for the same~$M_i = \overline{M}_i$. For instance, a standard activation function~$\varphi_i(v_i) = \tanh (v_i)$ is an odd function.

For error analysis, we use~$\overline{M}(\lambda)$ instead of~$M(\lambda)$ for controllability. Namely, we employ
\begin{align}\label{eq:gcon-odd}
    &\begin{bmatrix} A & B^w & B^u \end{bmatrix}^\top
    X 
    \begin{bmatrix} A & B^w & B^u \end{bmatrix}
        - \diag(\ell_X^2 X, \0_{q \times q}, \I_m)
    \nonumber\\
    &\preceq - {N^u}^\top \overline{M}(\lambda_X) N^u.
\end{align}
For a given~$\ell_X \in [0,1]$, if this LMI has a pair of solutions~$X \succ \0_{n \times n}$ and~$\lambda_X \in \bR_{\ge 0}^q$ for the REN~\eqref{eq:REN}, then we call~$X$ an \emph{odd IGICG} with multiplier~$\lambda_X$ and factor~$\ell_X$ in order to distinguish with an IGICG. Only the difference from the LMI~\eqref{eq:gcon} for an IGICG is that~$M(\lambda_X)$ is replaced by~$\overline{M}(\lambda_X)$. Thus, Theorems~\ref{thm:gcon} and~\ref{thm:GIG-sr} for an IGICG also applies to an odd IGICG.

Now, we are ready to provide an apriori upper error bound for state reduction by generalized incremental balancing.

\begin{secthm}[State-Reduction Error]\label{thm:err-sr}
    Under Assumptions~\ref{asm:mlp} and~\ref{asm:mlp-odd}, suppose that the REN~\eqref{eq:REN} is well-posed and admits
    \begin{enumerate}
        \item an odd IGICG~$X \succ \0_{n \times n}$ with multiplier~$\lambda_X \in \bR_{\ge 0}^q$ and factor~$\ell_X \in [0, 1]$;

        \item a GIOG~$Y \succ \0_{n \times n}$ with multiplier~$\lambda_Y \in \bR_{\ge 0}^q$ and factor~$\ell_Y \in [0, 1]$.
    \end{enumerate}
    In addition, suppose that
    \begin{enumerate}\setcounter{enumi}{2}
        \item \label{item3:err-sr} for these~$X$ and~$Y$, the coordinates are generalized incrementally balanced, i.e.,~\eqref{eq:gbal} holds for~$T = \I_n$.
    \end{enumerate}
    Then, for arbitrary~$s = 1, \dots, g-1$ (i.e., $r=i_1 + \cdots + i_s$), the REN~\eqref{eq:REN} and state-reduced REN~\eqref{eq:REN-sr} satisfy
    \begin{align}\label{eq:err-sr}
        \|y-y_{\rm sr}\|_{[0,t]} \le 2 \sum_{j=s+1}^g \sigma_j \|u\|_{[0,t]}, 
        \quad 
        \forall t \in \bZ_{\ge 0}
    \end{align}
    for all~$u: \bZ_{\ge 0} \to \bR^m$, where~$x(0)=\0_n$ and~$x_{\rm sr}(0) = \0_r$.
\end{secthm}
\begin{proof}
    The proof is in Appendix~\ref{pf:err-sr}.
\end{proof}


\subsection{Extension to Biased Case}\label{sec:bias}
In this subsection, we discuss how to extend our results to the REN with the bias terms~$b^x \in \bR^n$, $b^v \in \bR^q$, and~$b^y \in \bR^p$:
\begin{align}\label{eq:REN-bias}
    \left\{\begin{aligned}
        \begin{bmatrix}
            x^+ \\ v \\ y
        \end{bmatrix}
        &=
        \begin{bmatrix}
            A & B^w & B^u & b^x \\ 
            C^v & D^{v,w} & D^{v,u} & b^v\\ 
            C^y & D^{y,w} & D^{y,u} & b^y
        \end{bmatrix}
        \begin{bmatrix}
            x \\ w \\ u \\ 1
        \end{bmatrix},\\
        w &= \Phi (v).
        \end{aligned}\right.
\end{align}
By viewing $\bar u := [\begin{matrix} u^\top & 1 \end{matrix}]^\top$ as a new input and defining~$\bar B^u := \begin{bmatrix} B^u & b^x \end{bmatrix}$, $\bar D^{v,u} := \begin{bmatrix} D^{v,u} & b^v \end{bmatrix}$, and $\bar D^{y,u} := \begin{bmatrix} D^{y,u} & b^y \end{bmatrix}$, we can represent the REN~\eqref{eq:REN-bias} with the bias terms as a bias-free REN~\eqref{eq:REN-bias}:
\begin{align}\label{eq2:REN-bias}
    \left\{\begin{aligned}
        \begin{bmatrix}
            x^+ \\ v \\ y
        \end{bmatrix}
        &=
        \begin{bmatrix}
            A & B^w & \bar B^u \\ 
            C^v & D^{v,w} & \bar D^{v,u} \\ 
            C^y & D^{y,w} & \bar D^{y,u}
        \end{bmatrix}
        \begin{bmatrix}
            x \\ w \\ \bar u
        \end{bmatrix},\\
        w &= \Phi (v).
        \end{aligned}\right.
\end{align}

Consequently, Theorem~\ref{thm:GIG-sr} for generalized Gramian preservation and Theorem~\ref{thm:err-sr} for an error bound on state reduction can be applied to the biased case. However, the error bound~\eqref{eq:err-sr} is stated in terms of the truncated~$\ell_2$-norm, and the truncated~$\ell_2$-norm of~$\bar u$ grows undoubtedly in~$t \in \bZ_{\ge 0}$. 

If the contractivity factors~$\ell_X$ and~$\ell_Y$ of an IGICG~\eqref{eq:gcon} and GIOG~\eqref{eq:gob} are less than one, we can obtain an error bound which remains bounded in~$t \in \bZ_{\ge 0}$ by using the truncated~$\ell_2$-norm weighted by~$\ell : = \max \{\ell_X, \ell_Y\} \in [0, 1)$. As a corollary of Theorem~\ref{thm:err-sr}, we provide such an error bound as follows.

\begin{seccor}[State-Reduction Error in Biased Case]\label{cor:err-sr-bias}
    Under Assumptions~\ref{asm:mlp} and~\ref{asm:mlp-odd}, suppose that the biased REN~\eqref{eq2:REN-bias} is well-posed and admits
    \begin{enumerate}
        \item an odd IGICG~$X \succ \0_{n \times n}$ with multiplier~$\lambda_X \in \bR_{\ge 0}^q$ and factor~$\ell_X \in [0, 1)$;

        \item a GIOG~$Y \succ \0_{n \times n}$ with multiplier~$\lambda_Y \in \bR_{\ge 0}^q$ and factor~$\ell_Y \in [0, 1)$.
    \end{enumerate}
    Define~$\ell : = \max \{\ell_X, \ell_Y\} \in [0, 1)$.
    If item~\ref{item3:err-sr} of Theorem~\ref{thm:err-sr} holds, then, for arbitrary~$s = 1, \dots, g-1$ (i.e., $r=i_1 + \cdots + i_s$), the biased REN~\eqref{eq:REN-bias} and its state-reduced REN satisfy
    \begin{align}\label{eq:err-sr-bias}
        &\|y - y_{\rm sr}\|_{\ell, [0,t]} \nonumber\\
        &\le 2 \sum_{j=s+1}^g \sigma_j \left( \|u \|_{\ell, [0,t]} + \frac{1}{\sqrt{1-\ell^2}}\right), 
        \quad 
        \forall t \in \bZ_{\ge 0}
    \end{align}
    for all~$u: \bZ_{\ge 0} \to \bR^m$, where~$x(0)=\0_n$ and~$x_{\rm sr}(0) = \0_r$.
\end{seccor}
\begin{proof}
    The proof is in Appendix~\ref{pf:err-sr-bias}.
\end{proof}

The error bound~\eqref{eq:err-sr-bias} consists of the weighted truncated~$\ell_2$-norm of the input~$u$ and the constant term~$1/\sqrt{1-\ell^2}$ arising from the bias terms. This bound remains finite whenever~$\|u\|_{\ell, [0,t]}$ is finite. Moreover, this bound can be used to derive error bounds with respect to other norms. For instance, since the $k = r$ term in the weighted truncated~$\ell_2$-norm has weight~$\ell^0 = 1$, we have
\begin{align*}
    |y(r) - y_{\rm sr}(r)|_2
    \le \|y - y_{\rm sr}\|_{\ell, [0,r]}.
\end{align*}
Furthermore, $\ell \in [0, 1)$ implies~$\|u\|_{\ell, [0,r]} \le \|u\|_{[0,r]}$. Combining these inequalities with~\eqref{eq:err-sr-bias} for~$t = r$ yields
\begin{align*}
    |y(r) - y_{\rm sr}(r)|_2
    \le 2 \sum_{j=s+1}^g \sigma_j \left( \|u\|_{[0,r]} + \frac{1}{\sqrt{1-\ell^2}} \right).
\end{align*}
Since~$\|u\|_{[0,r]} \le \|u\|_{[0,t]}$ for any~$r \in [0, t]$ and~$r$ is arbitrary, we obtain
\begin{align*}
    \sup_{k \in [0, t]} |y(k) - y_{\rm sr}(k)|_2
    \le 2 \sum_{j=s+1}^g \sigma_j \left( \|u\|_{[0,t]} + \frac{1}{\sqrt{1-\ell^2}} \right).
\end{align*}
That is, the truncated~$\ell_\infty$-norm of the output error is bounded in terms of the truncated~$\ell_2$-norm of the input.


\section{Activation Reduction}\label{sec:ar}
In this section, we consider reducing the number of activation functions rather than the state dimension. We again rely on an IGICG and a GIOG, but their associated multipliers play the central roles. We show that a mild condition~$M_{i,(1,1)} \ge 0$ on the reduced multiplier matrices is key to preserving an IGICG and a GIOG; a standard activation function~$\varphi_i(v_i) = \tanh (v_i)$ satisfies this. Moreover, under the equality~$M_{i,(1,1)} = 0$ and odd-type Assumption~\ref{asm:mlp-odd} on the activation functions, we analyze the output error for identical inputs. In contrast to state reduction, we do not need to apply a change of coordinates for activation reduction because multipliers are coordinate free.


\subsection{Activation-Reduced REN}
Reducing activation functions corresponds to selecting~$v_i=0$ for $i=\kappa+1,\dots,q$. Accordingly, we have~$w_i=0$ for $i=\kappa+1,\dots,q$, by item~\ref{item2:mlp} of Assumption~\ref{asm:mlp}. To coincide with this, we decompose vectors~$v$, $w$, function~$\Phi (v)$, and matrices~$B^w$, $C^v$, $D^{v,w}$, $D^{v,u}$, and~$D^{y,w}$ as follows:
\begin{align}\label{eq:mat-ar}
    v &= \begin{bmatrix}v_\alpha \\ v_\beta\end{bmatrix},
    \quad
    w = \begin{bmatrix}w_\alpha \\ w_\beta\end{bmatrix},
    \quad
    \Phi (v) = \begin{bmatrix}\Phi_{\rm ar} (v_\alpha) \\ \Phi_\beta (v_\beta)\end{bmatrix},
   \nonumber\\
    C^v &= \begin{bmatrix}C^v_\alpha \\ C^v_\beta\end{bmatrix},
    \quad
    D^{v,w} = \begin{bmatrix}
            D^{v,w}_\alpha & D^{v,w}_{\alpha,\beta} \\ 
            D^{v,w}_{\beta,\alpha} & D^{v,w}_\beta 
        \end{bmatrix}, 
    \quad
    D^{v,u} = \begin{bmatrix}D^{v,u}_\alpha \\ D^{v,u}_\beta \end{bmatrix},
    \nonumber\\
    B^w &= \begin{bmatrix}B^w_\alpha & B^w_\beta\end{bmatrix},
    \quad
    D^{y,w} = \begin{bmatrix}D^{y,w}_\alpha & D^{y,w}_\beta \end{bmatrix},
\end{align}
where~$v_\alpha \in \bR^\kappa$. Then, the corresponding activation-reduced REN is
\begin{align}\label{eq:REN-ar}
    \left\{\begin{aligned}
        \begin{bmatrix}
            x_{\rm ar}^+ \\ v_{\rm ar} \\ y_{\rm ar}
        \end{bmatrix}
        &=
        \begin{bmatrix}
            A & B^w_\alpha & B^u \\ 
            C^v_\alpha & D^{v,w}_\alpha & D^{v,u}_\alpha \\ 
            C^y & D^{y,w}_\alpha & D^{y,u}
        \end{bmatrix}
        \begin{bmatrix}
            x_{\rm ar} \\ w_{\rm ar} \\ u
        \end{bmatrix},\\
        w_{\rm ar} &= \Phi_{\rm ar} (v_{\rm ar}) .
    \end{aligned}\right.
\end{align}

We consider the incremental multiplier matrix for the activation-reduced REN~\eqref{eq:REN-ar}. Define~$\lambda_{\rm ar}:=[\begin{matrix} \lambda_1 & \cdots & \lambda_\kappa \end{matrix}]^\top$ and~$M_{\rm ar}:\bR_{\ge 0}^\kappa \to \bR^{2\kappa \times 2\kappa}$ by
\begin{align}\label{eq:M-ar}
    M_{\rm ar} (\lambda_{\rm ar}) := 
    \begin{bmatrix}
        M_{{\rm ar},(1,1)} {\rm diag}(\lambda_{\rm ar}) & 
        M_{{\rm ar},(1,2)} {\rm diag}(\lambda_{\rm ar}) \\
        \star & M_{{\rm ar},(2,2)} {\rm diag}(\lambda_{\rm ar})
    \end{bmatrix},
\end{align}
where~$M_{{\rm ar},(j,k)} = {\rm diag}(M_{1,(j,k)},\dots,M_{\kappa,(j,k)})$, $j,k=1,2$. Also, define
\begin{align*}
    N_{\rm ar}^u &:=
    \begin{bmatrix}
        C_\alpha^v & D_\alpha^{v,w} & D_\alpha^{v,u}\\ 
        \0_{\kappa \times n} & \I_\kappa & \0_{\kappa \times m} 
    \end{bmatrix} \in \bR^{2\kappa \times (n+\kappa+m)},
    \\
    N_{\rm ar}^y&:=
    \begin{bmatrix}
        C_\alpha^v & D_\alpha^{v,w} \\ 
        \0_{\kappa \times n} & \I_\kappa
    \end{bmatrix} \in \bR^{2\kappa \times (n+\kappa)}.
\end{align*}
Then, similarly to~\eqref{eq:con-mlp}, we have
\begin{align*}
    &\left| N_{\rm ar}^u
    \begin{bmatrix}
        x_{\rm ar} - x'_{\rm ar} \\ 
        \Phi_{\rm ar} (v_{\rm ar}) - \Phi_{\rm ar}(v'_{\rm ar}) \\ 
        u - u'
    \end{bmatrix}\right|_{M_{\rm ar}(\lambda_{\rm ar})}^2 
    \\
    &=
    \sum_{i=1}^\kappa \lambda_i 
    \left|\begin{bmatrix} 
        v_{{\rm ar},i} - v'_{{\rm ar},i} \\ \varphi_i(v_{{\rm ar},i}) - \varphi_i(v'_{{\rm ar},i})
    \end{bmatrix}\right|_{M_i}^2
    \ge 0
\end{align*}
for all~$(x_{\rm ar},u), (x'_{\rm ar},u') \in \bR^n \times \bR^m$, where~$v_{\rm ar}, v'_{\rm ar}$ are consistent with~\eqref{eq:REN-ar}. In particular when~$u'=u$, similarly to~\eqref{eq:ob-mlp}, we obtain
\begin{align*}
    \left| N_{\rm ar}^y
    \begin{bmatrix}
        x_{\rm ar} - x'_{\rm ar} \\ 
        \Phi_{\rm ar}(v_{\rm ar}) - \Phi_{\rm ar}(v'_{\rm ar})
    \end{bmatrix} \right|_{M_{\rm ar}(\lambda_{\rm ar})}^2
    \ge 0
\end{align*}
for all~$x_{\rm ar}, x'_{\rm ar} \in \bR^n$ and~$u \in \bR^m$.


\subsection{Well-Posedness of Activation-Reduced REN}
Differently from state reduction, preserving the well-posedness requires an additional mild assumption. In other words, it is not guaranteed that for each~$(x_{\rm ar},u) \in \bR^n \times \bR^m$, the algebraic equation:
\begin{align}\label{eq:w-ar}
    w_{\rm ar} 
    = \Phi_{\rm ar}(C_\alpha^v x_{\rm ar} + D_\alpha^{v,w} w_{\rm ar} + D_\alpha^{v,u} u)    
\end{align}
has a unique solution~$w_{\rm ar}^*(x_{\rm ar},u) \in \bR^\kappa$. 

However, if the sufficient condition in Theorem~\ref{thm:wp} holds, and if~$M_{i,(1,1)} \ge 0$ for all~$i=\kappa + 1,\dots,q$, then the activation-reduced REN~\eqref{eq:REN-ar} is well-posed, as stated below.

\begin{secasm}[Non-negativity of $M_{i,(1,1)}$] \label{asm:M}
    Suppose that~$M_{i,(1,1)} \ge 0$ for all~$i = \kappa+1, \dots, q$.
    \red
\end{secasm}

\begin{secthm}[Well-Posedness Preservation under Activation Reduction]\label{thm:wp-ar}
    Under Assumptions~\ref{asm:mlp} and~\ref{asm:M}, suppose that the REN~\eqref{eq:REN} satisfies~\eqref{eq:wp} for some~$\lambda \in \bR_{\ge 0}^q$. Then, we have
    \begin{align}\label{eq:wp-ard}
        \begin{bmatrix} D_\alpha^{v,w} \\ \I_\kappa \end{bmatrix}^\top
        M_{\rm ar} (\lambda_{\rm ar})
        \begin{bmatrix} D_\alpha^{v,w} \\ \I_\kappa \end{bmatrix}
        \prec \0_{\kappa \times \kappa}.
    \end{align}
    Thus, the activation-reduced REN~\eqref{eq:REN-ar} is well-posed, and the unique solution~$w_{\rm ar}^* (x_{\rm ar},u)$ to~\eqref{eq:w-ar} is continuous in~$(x_{\rm ar},u) \in \bR^n \times \bR^m$. Moreover, if~$\Phi_{\rm ar} (v_{\rm ar})$ is Lipschitz in~$v_{\rm ar} \in \bR^\kappa$, then~$w_{\rm ar}^*(x_{\rm ar},u)$ is Lipschitz in~$(x_{\rm ar},u) \in \bR^n \times \bR^m$.
\end{secthm}

\begin{proof}
    The proof is in Appendix~\ref{pf:wp-ar}.
\end{proof}

If the activation-reduced REN~\eqref{eq:REN-ar} is well-posed, define
\begin{align}\label{eq:v-ar}
    v_{\rm ar}^*(x_{\rm ar},u) 
    := C_\alpha^v x_{\rm ar} + D_\alpha^{v,w} w_{\rm ar}^*(x_{\rm ar},u) + D_\alpha^{v,u} u,
\end{align}
which implies
\begin{align}\label{eq2:v-ar}
    w_{\rm ar}^*(x_{\rm ar},u) = \Phi_{\rm ar} (v_{\rm ar}^*(x_{\rm ar},u)).
\end{align}

\begin{secrem}[Mildness of Assumption~\ref{asm:M}]
    Assumption~\ref{asm:M} holds whenever~$\varphi_i(v_i)$ is Lipschitz, one-sided Lipschitz, or weakly increasing~\cite[Lemma 3.25]{FB:26}. Moreover, if~$\varphi_i(v_i)$ is~$[\delta_1,\delta_2]$ slope restricted~\cite[Lemma 3.25]{FB:26}, then~$M_i$ can always be chosen such that~$M_{i,(1,1)} \ge 0$. In fact, $M_{i,(1,1)} \ge 0$ whenever~$\delta_1 \le 0$ and~$\delta_2 \ge 0$. Otherwise, if~$\delta_1 \ge 0$ (resp.~$\delta_2 \le 0$), then~$\varphi_i(v_i)$ is also~$[0,\delta_2]$ (resp.~$[\delta_1,0]$) slope-restricted. Thus, widening the slope interval yields~$M_{i,(1,1)} \ge 0$.
    \red
\end{secrem}

\begin{secrem}[Loop Transformations]
    Define~$\tilde \varphi_i(v_i):= \varphi (v_i) - \eta_i v_i$ for all~$i=1,\dots,q$, where~$\eta_i \in \bR$. From \eqref{eq:mlp}, the incremental quadratic constraint on~$\tilde \varphi_i(v_i)$ is
    \begin{align*}
        & \left|\begin{bmatrix}
            v_i - v'_i \\ \tilde\varphi_i(v_i) - \tilde\varphi_i(v'_i)
        \end{bmatrix}\right|_{\tilde M_i}^2
        \ge 0, 
        \\
        &\qquad
        \tilde M_i =
        \begin{bmatrix}
            \tilde M_{i,(1,1)} & M_{i,(1,2)} + \eta_i M_{i,(1,2)} \\
            \star & M_{i,(2,2)}
        \end{bmatrix}
        \nonumber\\
        &\qquad 
        \tilde M_{i,(1,1)} = \begin{bmatrix} 1 \\\eta_i \end{bmatrix}^\top M_i \begin{bmatrix} 1 \\\eta_i \end{bmatrix}.
    \end{align*}
    Thus, there exists~$\eta_i \in \bR$ such that~$\tilde M_{i,(1,1)} \ge 0$ if and only if~$M_i$ has a non-negative eigenvalue. Moreover, $\tilde M_{i,(1,1)} = 0$ can be achieved if~$M_i$ has one positive and one negative eigenvalues.

    When applying the loop transformations, $\eta \in \bR^q$ must be chosen such that~$\I_q - D^{v,w} \operatorname{diag}(\eta)$ is invertible. Applying changes of variables~$\tilde w_i = w_i - \eta_i v_i$ to the REN~\eqref{eq:REN} gives
    \begin{align*}
        &\left\{\begin{aligned}
            E (\eta) 
            \begin{bmatrix}
                x^+ \\ v \\ y
            \end{bmatrix}
            &=
            \begin{bmatrix}
                A & B^w & B^u \\ 
                C^v & D^{v,w} & D^{v,u} \\ 
                C^y & D^{y,w} & D^{y,u}
            \end{bmatrix}
            \begin{bmatrix}
                x \\ \tilde w \\ u
            \end{bmatrix},\\
                \tilde w &= \tilde\Phi (v),
            \end{aligned}\right.\\
            &\qquad
            E  (\eta): = \begin{bmatrix}
                \I_n & -B^w \operatorname{diag}(\eta) & \0_{q \times n} \\ 
                \0_{q \times n} & \I_q - D^{v,w} \operatorname{diag}(\eta) & \0_{q \times p} \\ 
                \0_{p \times n} & - D^{y,w}\operatorname{diag}(\eta) & \I_p
            \end{bmatrix}.
    \end{align*}
    Then, $E (\eta)$ is invertible if and only if $\I_q - D^{v,w} \operatorname{diag}(\eta)$ is so.~\red
\end{secrem}


\subsection{Gramian Preservation under Activation Reduction}
Again assuming~$M_{i,(1,1)} \ge 0$ for all~$i=\kappa + 1,\dots,q$, we show that activation reduction preserves both an IGICG and a GIOG as follows.

\begin{secthm}[Gramian Preservation under Activation Reduction]\label{thm:GIG-ar}
    Under Assumptions~\ref{asm:mlp} and~\ref{asm:M}, suppose that the REN~\eqref{eq:REN} admits
    \begin{enumerate}
        \item an IGICG~$X \succ \0_{n \times n}$ with multiplier~$\lambda_X \in \bR_{\ge 0}^q$ and factor~$\ell_X \in [0, 1]$;

        \item a GIOG~$Y \succ \0_{n \times n}$ with multiplier~$\lambda_Y \in \bR_{\ge 0}^q$ and factor~$\ell_Y \in [0, 1]$.
    \end{enumerate}
    Then, for the activation-reduced REN~\eqref{eq:REN-ar},
    \begin{enumerate}\renewcommand{\labelenumi}{(\Roman{enumi})}
        \item $X$ is an IGICG with multiplier~$\lambda_{X,{\rm ar}}:=[\begin{matrix} \lambda_{X,1}& \cdots & \lambda_{X,\kappa} \end{matrix}]^\top$ and factor~$\ell_X$;

        \item $Y$ is a GIOG with multiplier~$\lambda_{Y,{\rm ar}}:=[\begin{matrix} \lambda_{Y,1}& \cdots & \lambda_{Y,\kappa} \end{matrix}]^\top$ and factor~$\ell_Y$.
    \end{enumerate}
\end{secthm}

\begin{proof}
    The proof is in Appendix~\ref{pf:GIG-ar}.
\end{proof}

Similarly to state reduction, Theorem~\ref{thm:GIG-ar} implies that the activation-reduced REN~\eqref{eq:REN-ar} also satisfies~\eqref{eq:ISS} and~\eqref{eq:IOS}. Thus, those stability properties are preserved under activation reduction.


\subsection{Activation-Reduction Error}
Similarly to state reduction, we obtain an apriori upper error bound for activation reduction under the equality~$M_{i,(1,1)} = 0$ for all~$i=\kappa + 1,\dots,q$ and odd-type nonlinearity Assumption~\ref{asm:mlp-odd}, as stated below.

\begin{secthm}[Activation-Reduction Error]\label{thm:err-ar}
    Consider the REN~\eqref{eq:REN} under Assumptions~\ref{asm:mlp} and~\ref{asm:mlp-odd}. Suppose that
    \begin{enumerate}
        \item \label{item1:err-ar} the REN satisfies~\eqref{eq:wp} for some~$\lambda \in \bR_{\ge 0}^q$;
    
        \item the REN admits an odd IGICG~$X \succ \0_{n \times n}$ with multiplier~$\lambda_X \in \bR_{\ge 0}^q$ and factor~$\ell_X \in [0, 1]$;

        \item the REN admits a GIOG~$Y \succ \0_{n \times n}$ with multiplier~$\lambda_Y \in \bR_{\ge 0}^q$ and factor~$\ell_Y \in [0, 1]$;

        \item \label{item4:err-ar} $M_{i,(1,1)} = \overline{M}_{i,(1,1)} = 0$, $\lambda_{X,i} > 0$, and $M_{i,(1,2)} \overline{M}_{i,(1,2)} > 0$ for all~$i=\kappa + 1,\dots, q$.
    \end{enumerate}
    Then, for arbitrary~$\kappa = 1,\dots,q-1$, the REN~\eqref{eq:REN} and activation-reduced REN~\eqref{eq:REN-ar} satisfy
    \begin{align}\label{eq:err-ar}
        &\|y-y_{\rm ar}\|_{[0,t]} 
        \le 2 \sum_{i=\kappa+1}^q \rho_i \|u\|_{[0,t]},
        \quad \forall t \in \bZ_{\ge 0},
        \nonumber\\
        &\qquad 
        \rho_i := \left(\frac{\lambda_{Y,i} M_{i,(1,2)}}{\lambda_{X,i} \overline{M}_{i,(1,2)}}\right)^{1/2}
    \end{align}
    for all~$u: \bZ_{\ge 0} \to \bR^m$, where~$x(0) = x_{\rm ar}(0) = \0_n$.
\end{secthm}
\begin{proof}
    The proof is in Appendix~\ref{pf:err-ar}.
\end{proof}

For state reduction, incremental Gramians characterize importance of states. For activation reduction, multipliers characterize importance of activation functions, and thus we do not need a change of coordinates for activation reduction. Theorem~\ref{thm:err-ar} suggests removing activation functions corresponding to smaller~$\rho_i$, which is analogous to Theorem~\ref{thm:err-sr} that suggests removing states corresponding to smaller~$\sigma_i$.

\begin{secrem}[Joint State and Activation Reduction]\label{rem:jerr}
    Combining Theorems~\ref{thm:err-sr} and~\ref{thm:err-ar} leads to an upper error bound for joint state and activation reduction under the zero initial conditions: for all~$t \in \bZ_{\ge 0}$,
    \begin{align*}
        \|y-y_{\rm r}\|_{[0,t]}
        \le 2 \left( \sum_{j=s+1}^g \sigma_j + \sum_{i=\kappa+1}^q \rho_i \right)
        \|u\|_{[0,t]},
    \end{align*}
    where~$y_{\rm r}$ denotes the output of the REN obtained by truncating both~$x_b$ in the incrementally generalized balanced coordinates and the last~$q-\kappa$ activation channels. Both state- and activation-reduction can be carried out using an IGICG (or odd IGICG) and a GIOG. Hence, it suffices to solve a single pair of LMIs~\eqref{eq:gcon} (or~\eqref{eq:gcon-odd}) and~\eqref{eq:gob} for both reductions, and it further yields the a priori error bound given above.
    \red
\end{secrem}

\begin{secrem}[Biased Case]
    Following the approach to Section~\ref{sec:bias}, Theorem~\ref{thm:GIG-ar} for generalized Gramian preservation and Theorem~\ref{thm:err-ar} for an error bound on activation reduction extend to the biased case. In particular, the activation reduction error bound~\eqref{eq:err-ar} becomes
    \begin{align*}
        &\|y-y_{\rm ar}\|_{\ell, [0,t]} \\\
        &\le 2 \sum_{i=\kappa+1}^q \rho_i \left( \|u\|_{\ell, [0,t]} + \frac{1}{\sqrt{1-\ell^2}}\right),
        \quad \forall t \in \bZ_{\ge 0}.
    \end{align*}
    Consequently, an error bound for joint state and activation reduction in Remark~\ref{rem:jerr} can also be extended.
    \red
\end{secrem}


\section{Numerical Example}
The state and activation reduction methods are evaluated in this section numerically.
We take the contractive acyclic REN that was learned in~\cite{MR-RW-IRM:24} on the Wiener-Hammerstein benchmark dataset~\cite{WHDataset}, which has parameters~$m=p=1$, $n=40$, and~$q=100$, and uses ReLu activation functions.
We refer to~\cite{MR-RW-IRM:24} for the details about the training of this model.
For compatibility with our study, we set all bias terms equal to zero and we take the tanh activation function, which satisfies Assumptions~\ref{asm:mlp}, \ref{asm:mlp-odd}, and \ref{asm:M} with matrices
\begin{equation*}
    M_i = \bar M_i = \begin{bmatrix}
        0 & 1 \\ -1 & 2
    \end{bmatrix}, \quad i=1,2,\ldots,q.
\end{equation*}
The code and data for this example can be accessed through \url{https://github.com/FahimShakib}. 

\subsection{State and Activation Reduction}
We first compute an IGICG $X$ with multiplier~$\lambda_X$ by selecting~$\ell_X=1$ and solving LMI~\eqref{eq:gcon} with the objective to maximize the sum of the multipliers~$\lambda_X$, i.e.,~$\mathbb{1}_q^\top \lambda_X$, where~$\mathbb{1}_q\in\bR^q$ is a column with all elements~$1$.
Note that since~$\bar M_i=M_i, i =1,\ldots,q$, the pair~$(X,\lambda_X)$ is also an odd IGICG that satisfies~\eqref{eq:gcon-odd}.
Analogously, we compute a GIOG~$Y$ with multiplier~$\lambda_Y$ by selecting~$\lambda_Y=1$ and solving LMI~\eqref{eq:gob} with the objective to minimize the sum of the multipliers~$\lambda_Y$, i.e.,~$\mathbb{1}_q^\top \lambda_Y$.
Note that the pairs~$(X,\lambda_X)$ and~$(Y,\lambda_Y)$ that we computed may not be the ones that provide the tightest error bound.

After applying a change of coordinates, as outlined in Section~\ref{S:balred}, we identify the constants~$\sigma_i$, $i=1,\ldots,n$ ($g=n$).
These constants play a central role in the error bound for state reduction in~\eqref{eq:err-sr} in Theorem~\ref{thm:err-sr}.
Analogously, we compute the constants~$\rho_i$, $i=1,\ldots,q$, through~\eqref{eq:err-ar}.
These constants define the error bound for activation reduction, as presented in Theorem~\ref{thm:err-ar}.

\begin{figure}[t]
  \centering
  \includegraphics[width=1\linewidth]{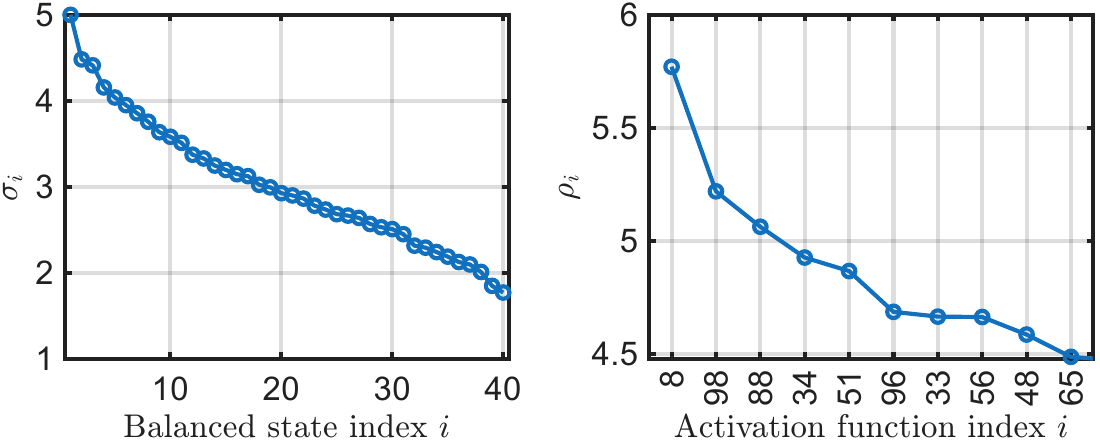}
  \caption{Constants~$\sigma_i$, $i= 1,\ldots,n$ for state reduction (left) and the ten largest constants in~$\{\rho_1,\ldots,\rho_q\}$ for activation reduction (right). }
  \label{fig:constants}
\end{figure}

Since the states in balanced coordinates are ordered, the constants~$\sigma_i$ are decreasing.
Figure~\ref{fig:constants} (left) displays~$\sigma_i$, $i = 1,\ldots,n$ for the considered REN.
In contrast, there is no ordering in~$\rho_i$, $i=1\ldots,q$.
Therefore, the 10 largest~$\rho_i$ has been plotted in Figure~\ref{fig:constants} (right).
Based on this figure, an informed selection can be made for the number of states and activation function to retain in a state, activation, or joint state and activation reduction with a guaranteed a priori error bound.

\subsection{Experiment Design and Error Quantification}
The quality of a reduced-state, reduced-activation, or jointly reduced state-and-activation REN is assessed based on its ability to reproduce the output of the original, unreduced REN. To this end, we generate a set of input sequences and apply them to both the original and corresponding reduced RENs.

Specifically, we generate~$K$ input sequences~$u^{(j)}:[0,N-1] \to \bR^m$, $j=1,\ldots,K$, where each element~$u^{(j)}(k)$ is independently drawn from a standard normal distribution, $\mathcal{N}(0,\I_m)$. For each sequence, we additionally draw a bias~$\mu^{(j)}$ and a scaling factor~$s^{(j)}$ independently from uniform distributions over~$[-2,2]$ and~$[0.1,10]$, respectively. The resulting input sequences are given by
\begin{equation*}
    \tilde{u}^{(j)}=s^{(j)}u^{(j)}+\mu^{(j)}, \quad j=1,\ldots,K.
\end{equation*}
Throughout the numerical study, we use~$K=100$ input sequences of length~$N=1000$, and we keep the inputs fixed across all experiments.

We denote the output response of a REN with sequence length~$N$ and initialized at the zero initial condition to an input sequence $u$ with length~$N$ by~$\cR_{{(n,q)}}(u)$. Here, $n$ and~$q$ denote the number of retained states and activation functions, respectively. The original REN corresponds to~$(n,q)=(40,100)$, whereas any REN with~$r<40$ or~$\kappa<100$ is considered a reduced REN.
For sequence~$j=1,\dots,K$ and reduced REN with~$(r,\kappa)$, we quantify the prediction error with respect to the original REN with~$(n,q)$ by the normalized truncated~$\ell_2$-norm and its average of~$j$, respectively:
\begin{subequations}\label{eq:errorquantification}
\begin{align}
    \varepsilon^{(j)}_{(r,\kappa)} &= \frac{\norm{\cR_{{(n,q)}}(u^{(j)}) - \cR_{{(r,\kappa)}}(u^{(j)})}}{\norm{\cR_{{(n,q)}}(u^{(j)})}}, \\
    \bar\varepsilon_{(r,\kappa)} &= \frac{1}{K}\sum_{j=1}^K \varepsilon_{(r,\kappa)}^{(j)}.\label{eq:errorquantification_b}
\end{align}
\end{subequations}

We compare the prediction errors of RENs reduced using the proposed approach with those obtained by randomly removing states and activation functions.
For random state removal, we first generate a random orthogonal state transformation matrix, apply the corresponding change of coordinates, and subsequently truncate the last~$(n-r)$ states. 
Note that this approach does not guarantee the preservation of the contraction property of the original REN.
For random activation removal, we randomly select~$(q-\kappa)$ distinct activation functions by drawing integers uniformly from the set~$\{1,\ldots,q\}$ and removing the corresponding activations.
This approach preservers the contraction property of the original REN.

To distinguish the responses of RENs reduced using the proposed approach from those obtained through random removal, we denote the latter by~$\cR_{(r,\kappa,\star)}(u)$. Analogously to~\eqref{eq:errorquantification}, we define the corresponding prediction errors~$\varepsilon^{(j)}_{(r,\kappa,\star)}$ and their averages~$\bar{\varepsilon}_{(r,\kappa,\star)}$.
For each reduction configuration (state, activation, or joint state-and-activation reduction), we perform~$S= 20$ independent random reductions.

\subsection{Empirical Simulation Results}
\begin{figure}[t]
  \centering
  \includegraphics[width=0.9\linewidth]{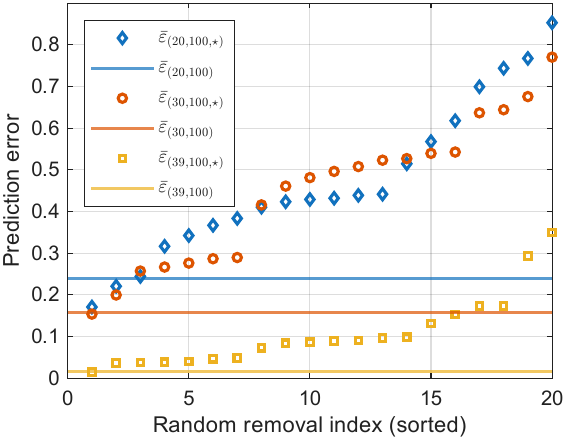}
  \caption{Prediction error~$\bar\varepsilon_{(r,q)}$ in~\eqref{eq:errorquantification_b} for state reduction with~$r = 20$, $30$, $39$, where solid lines (ours) is compared to removing states randomly.}
  \label{fig:state_red}
\end{figure}

We consider state reduction to~$r = 20$, $30$, and~$39$, while keeping the original number of activation functions, $q=100$. 
The prediction error, as defined in~\eqref{eq:errorquantification_b}, is depicted in Figure~\ref{fig:state_red}. 
First, we observe the expected ordering
\begin{equation*}
    \bar\varepsilon_{(39,100)} < \bar\varepsilon_{(30,100)} < \bar\varepsilon_{(20,100)},
\end{equation*}
for the models reduced using the proposed approach, indicating that more aggressive state reduction generally leads to larger prediction errors. 
For all considered values of~$r$, the prediction error~$\bar\varepsilon_{(r,100)}$ is three orders of magnitude smaller than the corresponding error bound in~\eqref{eq:err-sr}.

We also observe that the proposed balancing-based approach generally achieves smaller prediction errors than randomly removing states. 
Note that randomly removing states can, in some cases, destroy the contraction property of the model. 
Nevertheless, random state removal can also yield smaller empirical prediction errors in certain cases. 
This can be attributed to the fact that the proposed approach is not optimal, which is consistent with balanced truncation for LTI systems, which is also not an optimal state reduction technique~\cite{ACA:05}. 
Overall, these empirical results indicate that the proposed approach generally identifies states that can be removed without significantly affecting the input-output behavior.

\begin{figure}[t]
  \centering
  \includegraphics[width=0.9\linewidth]{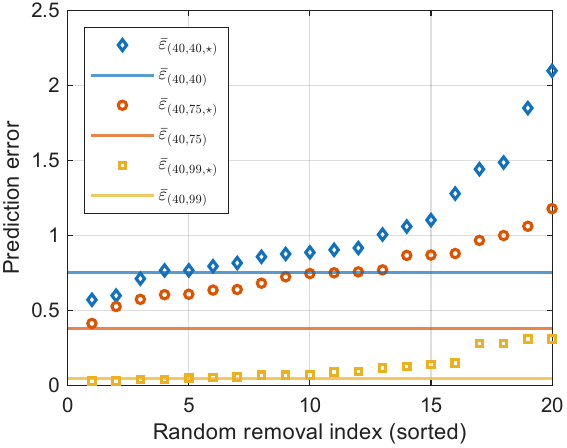}
  \caption{Prediction error~$\bar\varepsilon_{(n,\kappa)}$ in~\eqref{eq:errorquantification_b} for activation reduction with~$\kappa = 40$, $75$, $99$, where solid lines (ours) is compared to removing activation functions randomly.}
  \label{fig:act_red}
\end{figure}

Next, we consider activation function reduction to~$\kappa = 40$, $75$, and~$99$, while keeping the original number of states,~$n=40$. 
The corresponding prediction errors are depicted in Figure~\ref{fig:act_red}. 
Similarly to state reduction, we observe the expected ordering for the models reduced using the proposed approach, with larger values of~$\kappa$ resulting in smaller prediction errors. 
Furthermore, the obtained error bounds are three orders of magnitude larger than the corresponding prediction errors.

Compared to randomly removing activation functions, the proposed approach generally achieves smaller prediction errors. 
Nevertheless, random activation function removal can also yield smaller prediction errors in certain cases. 
As with state reduction, this is consistent with the fact that the proposed approach is not optimal. 
Moreover, the relative performance of the two approaches can depend on other factors, including the richness of the tested input signals.

\section{Conclusion}\label{sec:cnc}
In this paper, we have proposed a generalized incremental balancing framework for the RENs regarded as discrete-time implicit Lur'e systems. Using the incremental multiplier matrix, we have first derived a sufficient condition for well-posedness. We have then defined the generalized incremental controllability and observability Gramians through LMIs whose solutions are the Gramians together with their associated multipliers. The existence of these Gramians implies incremental input-to-state stability and incremental stability, respectively. Next, we have studied state reduction based on the generalized incremental Gramians and activation reduction based on the multipliers. Both reductions preserve the generalized incremental Gramians and the multipliers. Moreover, state reduction preserves well-posedness, while activation reduction does not in general. Nevertheless, the proposed sufficient condition for well-posedness is preserved by both reductions. Finally, for odd-type nonlinearities, we have established an apriori error bound for each of the two reductions. Future work includes estimating an apriori error bound for each reduction without the odd-type assumption on the nonlinearities.

\appendices
\renewcommand{\thesecthm}{\thesubsection.\arabic{secthm}}

\section{Proof of Theorem~\ref{thm:wp}}\label{pf:wp}
    (Well-posedness)
    Fix~$(x,u) \in \bR^n \times \bR^m$, and denote
    \begin{subequations}\label{pf1:wp}
        \begin{align}
            c &:= C^v x + D^{v,u} u,
            \label{pf1a:wp}\\
            \Psi^c (w) &:= \Phi(D^{v,w} w + c) - w.
            \label{pf1b:wp}
        \end{align}   
    \end{subequations}
    Then, $w$ satisfies~\eqref{eq:w} if and only if it satisfies~$\Psi^c (w) = \0_q$.
    
    We show that there exists $c$-independent~$\gamma (\lambda) > 0$ such that
    \begin{align}\label{pf2:wp}
        | w - w'| \le \gamma (\lambda) |\Psi^c (w) - \Psi^c (w')|,
        \quad \forall w, w' \in \bR^q.
    \end{align}
    From~\eqref{eq:wp}, there exists~$\varepsilon (\lambda) > 0$ such that
    \begin{align*}
        \begin{bmatrix} D^{v,w} \\ \I_q \end{bmatrix}^\top
        M(\lambda)
        \begin{bmatrix} D^{v,w} \\ \I_q \end{bmatrix} 
        \preceq - \varepsilon (\lambda) \I_q.
    \end{align*}
    Multiplying~$(w-w')^\top$ from left and~$w- w'$ from right yields 
    \begin{align}\label{pf3:wp}
        \left|\begin{bmatrix} D^{v,w} (w-w') \\ w-w' \end{bmatrix}\right|_{M(\lambda)}^2
        \le - \varepsilon (\lambda) |w-w'|^2, \; \\
        \forall w, w' \in \bR^q.
        \nonumber
    \end{align}

    Recall that
    \begin{subequations}\label{pf4:wp}
        \begin{align}
            v &\overset{\eqref{eq:REN}}{=} C^v x + D^{v,w} w + D^{v,u} u \overset{\eqref{pf1a:wp}}{=} D^{v,w} w + c
            \\
            v' &= D^{v,w} w' + c.
        \end{align}
    \end{subequations}
    Substituting these into~\eqref{eq:mlp} and computing their weighted sum lead to
    \begin{align*}
        0 & 
        \overset{\eqref{eq:mlp}}{\le} \sum_{i=1}^q \lambda_i
        \left|\begin{bmatrix}
            v_i - v'_i \\ \varphi_i(v_i) - \varphi_i(v'_i)
        \end{bmatrix}\right|_{M_i}^2
        \\
        &\overset{\eqref{eq:M},\eqref{pf4:wp}}{=}
        \left|\begin{bmatrix} 
            D^{v,w} (w - w') \\ \Phi(D^{v,w} w + c) - \Phi(D^{v,w} w' + c) 
        \end{bmatrix}\right|_{M(\lambda)}^2
        \\
        &\overset{\eqref{pf1b:wp}}{=}
        \left|\begin{bmatrix}
            D^{v,w} (w - w') \\ \Psi^c (w) - \Psi^c (w') + (w-w')
        \end{bmatrix}\right|_{M(\lambda)}^2
        \\
        &\overset{\eqref{pf3:wp}}{\le}
        2 \left|\begin{bmatrix}
            D^{v,w} (w - w') \\ w-w'
        \end{bmatrix}\right|_{M(\lambda)}^2
        +
        \left|\begin{bmatrix} 
            \0_q \\ \Psi^c (w) - \Psi^c (w')
        \end{bmatrix}\right|_{M(\lambda)}^2
        \\
        &\qquad
        - \varepsilon (\lambda) |w-w'|^2.
    \end{align*}
    Using~\eqref{eq:M}, this can be rewritten as
    \begin{align*}
        0 &\le 2 (\Psi^c (w) - \Psi^c (w'))^\top \\
        &\qquad
            \times ( M_{(1,2)} {\rm diag}(\lambda) D^{v,w}  + M_{(2,2)} {\rm diag}(\lambda)) (w - w')
        \\
        &\quad + |\Psi^c (w) - \Psi^c (w')|_{M_{(2,2)} {\rm diag}(\lambda)}^2 
        - \varepsilon (\lambda) |w-w'|^2.
    \end{align*}
    Taking the norm of each component in the first and second terms of the right-hand side gives
    \begin{align*}
        0 &\le a \, | \Psi^c (w) - \Psi^c (w') | \, | w-w'|
        \\
        &\quad + |M_{(2,2)} {\rm diag}(\lambda)| \, |\Psi^c (w) - \Psi^c (w')|^2 
            - \varepsilon (\lambda) |w-w'|^2, 
    \end{align*}
    where $a := 2 |M_{(1,2)} {\rm diag}(\lambda) D^{v,w} + M_{(2,2)} {\rm diag}(\lambda)|$. By Young's inequality, the first term in the right-hand side can be upper bounded as
    \begin{align*}
        &a \, | \Psi^c (w) - \Psi^c (w') | \, | w-w'| \\
        &\le \frac{\varepsilon (\lambda)}{2} \, | w-w'|^2 
        + \frac{a^2}{2\varepsilon (\lambda)} \, | \Psi^c (w) - \Psi^c (w') | ^2,
    \end{align*}
    and consequently,
    \begin{align*}
        &\frac{\varepsilon (\lambda)}{2} |w-w'|^2 \\
        &\le \left( \frac{a^2}{2\varepsilon (\lambda)}+ |M_{(2,2)} {\rm diag}(\lambda)|\right) \, | \Psi^c (w) - \Psi^c (w') | ^2.
    \end{align*}
    Taking the square root gives $c$-independent~$\gamma (\lambda) > 0$ satisfying~\eqref{pf2:wp}. 

    Using~\eqref{pf2:wp}, we now show that~$\Psi^c :\bR^q \to \bR^q$ is bijective for each~$c \in \bR^q$, which implies that $\Psi^c (w) = \0_q$ has a unique solution~$w \in \bR^q$. Since the injectivity follows from~\eqref{pf2:wp}, it suffices to show the surjectivity. From~\eqref{pf1b:wp} and item~\ref{item1:mlp} of Assumption~\ref{asm:mlp}, more precisely, the continuity of~$\Phi$, $\Psi^c$ is continuous. By the invariance of domain,~$\Psi^c (\bR^q)$ is open. We next show that~$\Psi^c (\bR^q)$ is closed. If~$\Psi^c (w_k) \to z$ for a sequence $\{w_k\}_{k \in \bZ_{\ge 0}}$, then~$\{\Psi^c (w_k)\}_{k \in \bZ_{\ge 0}}$ is Cauchy, and also~$\{w_k\}_{k \in \bZ_{\ge 0}}$ by~\eqref{pf2:wp}. Its limit~$w \in \bR^q$ satisfies $\Psi^c (w) = z$ by continuity of~$\Psi^c$, i.e., $z \in \Psi^c (\bR^q)$. Thus, $\Psi^c (\bR^q)$ is closed. Since~$\Psi^c (\bR^q)$ is non-empty, open, and closed, and since~$\bR^q$ is connected, $\Psi^c :\bR^q \to \bR^q$ is surjective.

    (Continuity of~$w^*(x,u)$)
    Since $c = C^v x + D^{v,u} u$ is a continuous function of~$(x,u)$, it suffices to show the continuity of the solution~$w^c$ to $\Psi^c (w^c) = \0_q$ in~$c$. Take~$c' \in \bR^q$. Substituting~$(w,w') = (w^c, w^{c'})$ into~\eqref{pf2:wp} leads to
    \begin{align*}
        | w^c - w^{c'}| 
        &\overset{\eqref{pf2:wp}}{\le}
            \gamma (\lambda) |\Psi^c (w^c) - \Psi^c (w^{c'})| 
        \\
        &\overset{\Psi^c (w^c) = \0_q, \eqref{pf1b:wp}}{=} 
            \gamma (\lambda) | \Phi(D^{v,w} w^{c'} + c) - w^{c'}|.
    \end{align*}
    From~$\Psi^{c'} (w^{c'}) = \0_q$ and~\eqref{pf1b:wp}, we obtain~$w^{c'} = \Phi(D^{v,w} w^{c'} + c')$, and consequently,
     \begin{align}\label{pf5:wp}
        | w^c - w^{c'}|
        \le \gamma (\lambda) & | \Phi(D^{v,w} w^{c'} + c) 
        \nonumber\\
        &\quad - \Phi(D^{v,w} w^{c'} + c')|.
    \end{align}
    
    On the other hand, substituting~$c = c'$, $w = \0_q$, and~$w' = w^{c'}$ into~\eqref{pf2:wp} leads to
    \begin{align*}
        |w^{c'}| 
        &\overset{\eqref{pf2:wp}}{\le} \gamma (\lambda) |\Psi^{c'} (\0_q) - \Psi^{c'} (w^{c'})|
            \\
        &\overset{\Psi^{c'} (w^{c'}) = \0_q}{=} \gamma (\lambda) |\Psi^{c'} (\0_q)|
        \overset{\eqref{pf1b:wp}}{=} \gamma (\lambda) |\Phi (c')|.
    \end{align*}
    Since~$\Phi$ is bounded on compact sets, $\{w^{c'} \in \bR^q : c' \in K\}$ is bounded for every compact~$K \subset \bR^q$. Taking~$K$ to be a compact neighborhood of~$c$, both arguments~$D^{v,w} w^{c'} + c$ and~$D^{v,w} w^{c'} + c'$ appearing in~\eqref{pf5:wp} lie in a fixed compact subset of~$\bR^q$ on which~$\Phi$ is uniformly continuous, and they differ by~$c - c'$. Therefore, $| w^c - w^{c'}| \to 0$ as~$c' \to c$. Since~$c' \in \bR^q$ is arbitrary, $w^c$ is continuous in~$c$.

    (Lipschitzness of~$w^*(x,u)$)
    If~$\Phi$ is $L$-Lipschitz, \eqref{pf5:wp} gives~$| w^c - w^{c'}| \le \gamma (\lambda) L |c - c'|$. Thus,~$w^c$ and consequently~$w^*(x,u)$ are Lipschitz. 
    \qed


\section{Proofs of Results in Section~\ref{sec:sr}}
\subsection{Proof of Theorem~\ref{thm:GIG-sr}}\label{pf:GIG-sr}
    Define
    \begin{align}
        L_{\rm sr}^u &:= 
        \diag\left( 
            \begin{bmatrix} \I_r \\ \0_{(n-r) \times r} \end{bmatrix}, \I_q, \I_m 
        \right),
        \label{pf1:gbal}\\
        L_{\rm sr}^y &:= 
        \diag\left( 
            \begin{bmatrix} \I_r \\ \0_{(n-r) \times r} \end{bmatrix}, \I_q 
        \right).
        \nonumber
    \end{align}
    Compute
    \begin{align*}
        \begin{bmatrix} A & B^w & B^u \end{bmatrix} L_{\rm sr}^u
        &\overset{\eqref{eq:mat-sr}}{=}
        \begin{bmatrix}
            A_a & A_{a,b} & B^w_a & B^u_a\\ 
            A_{b,a} & A_b & B^w_b & B^u_b
        \end{bmatrix} L_{\rm sr}^u
        \nonumber\\
        &\overset{\eqref{pf1:gbal}}{=} 
        \begin{bmatrix}
            A_a & B^w_a & B^u_a \\ 
            A_{b,a} & B^w_b & B^u_b
        \end{bmatrix},
    \end{align*}
    and
    \begin{align*}
        N^u L_{\rm sr}^u
        &\overset{\eqref{eq:Nu},\eqref{eq:mat-sr}}{=}
        \begin{bmatrix}
            \begin{bmatrix}C^v_a & C^v_b\end{bmatrix} & D^{v,w} & D^{v,u}\\ 
            \0_{q \times n} & \I_q & \0_{q \times m}
        \end{bmatrix} L_{\rm sr}^u
        \nonumber\\
        &\overset{\eqref{pf1:gbal}}{=}
        \begin{bmatrix} 
            C^v_a  & D^{v,w} & D^{v,u} \\ 
            \0_{q \times r} & \I_q & \0_{q \times m}
        \end{bmatrix} 
        =: N_{\rm sr}^u.
    \end{align*}
    Therefore, multiplying~\eqref{eq:gcon} (with representation~\eqref{eq:mat-sr}) by~${L_{\rm sr}^u}^\top$ from left and~$L_{\rm sr}^u$ from right leads to
    \begin{align}\label{pf4:gbal}
        &\begin{bmatrix}
            A_a & B^w_a & B^u_a\\ 
            A_{b,a} & B^w_b & B^u_b
        \end{bmatrix}^\top
        \diag(X_a, X_b)
        \begin{bmatrix}
            A_a & B^w_a & B^u_a\\ 
            A_{b,a} & B^w_b & B^u_b
        \end{bmatrix}
        \nonumber\\
        &\quad
        - \diag(\ell_X^2 X_a, \0_{q \times q}, \I_m) 
        \preceq 
        - {N_{\rm sr}^u}^\top M(\lambda_X) N_{\rm sr}^u.
    \end{align}
    Since~\eqref{eq:gcon} is non-strict, it is preserved, i.e., \eqref{pf4:gbal} holds even for rank-deficient~$L_{\rm sr}^u$.
    
    Moreover, we have
    \begin{align}\label{pf5:gbal}
        &\begin{bmatrix}A_a & B^w_a & B^u_a\end{bmatrix}^\top
         X_a
        \begin{bmatrix}A_a & B^w_a & B^u_a\end{bmatrix}
        \nonumber\\
        &=
        \begin{bmatrix}
            A_a & B^w_a & B^u_a\\ 
            A_{b,a} & B^w_b & B^u_b
        \end{bmatrix}^\top
        \nonumber\\
        &\qquad 
        \times \diag(X_a,\0_{(n-r) \times (n-r)})
        \begin{bmatrix}
            A_a & B^w_a & B^u_a\\ 
            A_{b,a} & B^w_b & B^u_b
        \end{bmatrix}
        \nonumber\\
        &\preceq
        \begin{bmatrix}
            A_a & B^w_a & B^u_a\\ 
            A_{b,a} & B^w_b & B^u_b
        \end{bmatrix}^\top
        \diag(X_a, X_b)
        \begin{bmatrix}
            A_a & B^w_a & B^u_a\\ 
            A_{b,a} & B^w_b & B^u_b
        \end{bmatrix}.
    \end{align}
    Combining~\eqref{pf4:gbal} and~\eqref{pf5:gbal} concludes that~$X_a$ is an IGICG with multiplier~$\lambda_X$ and factor~$\ell_X$.
    
    Similarly, multiplying~\eqref{eq:gob} by~${L_{\rm sr}^y}^\top$ from left and~$L_{\rm sr}^y$ from right concludes that~$Y_a$ is a GIOG with multiplier~$\lambda_Y$ and factor~$\ell_Y$.
    \qed


\subsection{Proof of Theorem~\ref{thm:err-sr}}\label{pf:err-sr}
For the sake of error analysis, we introduce the following auxiliary system:
\begin{align}\label{eq:REN-ax-sr}
    \left\{\begin{aligned}
        \begin{bmatrix}
            x'^+ \\ v' \\ y'
        \end{bmatrix}
        &=
        \begin{bmatrix}
            A & B^w & B^u \\ 
            C^v & D^{v,w} & D^{v,u} \\ 
            C^y & D^{y,w} & D^{y,u}
        \end{bmatrix}
        \begin{bmatrix}
            x' \\ w' \\ u
        \end{bmatrix}
        -
        \begin{bmatrix}
            d \\ \0_q \\ \0_p
        \end{bmatrix},\\
        w' &= \Phi (v'),
    \end{aligned}\right.
\end{align}
where the input~$u$ is the same as that for~\eqref{eq:REN}. The additional external input~$d \in \bR^n$ is selected so as to be consistent with state reduction. If we select~$x'_b(0) = \0_{n-r}$ and
\begin{align}\label{eq:d}
    d =
    \begin{bmatrix}
        \0_r \\ A_{b,a} x'_a + A_b x'_b + B^w_b w' + B^u_b u
    \end{bmatrix}, 
\end{align}
then~$x'_b(k) = \0_{n-r}$ for all~$k \in \bZ_{\ge 0}$. Thus, for the state-reduced REN~\eqref{eq:REN-sr}, we have~$y'(k) = y_{\rm sr}(k)$ for all~$k \in \bZ_{\ge 0}$, provided~$x'_a(0)=x_{\rm sr}(0)$. 

We first provide two auxiliary lemmas.

\begin{seclem}[State-Reduction Error Analysis by IGICG]\label{lem:gcon-err-sr}
    Under Assumption~\ref{asm:mlp-odd}, suppose that the REN~\eqref{eq:REN} is well-posed and admits an odd IGICG~$X \succ \0_{n \times n}$ with multiplier~$\lambda_X \in \bR_{\ge 0}^q$ and factor~$\ell_X \in [0, 1]$. Then, for the auxiliary system~\eqref{eq:REN-ax-sr}, we have
    \begin{align}\label{eq:gcon-err-sr}
        | x^+ + x'^+|_X^2 &- \ell_X^2 |x + x'|_X^2 
        \nonumber\\
            &+ 2 (x^+ + x'^+)^\top X d 
        \le 4 |u|^2
    \end{align}
    for all~$x, x', d \in \bR^n$ and~$u \in \bR^m$, where~$x$ denotes the state of the REN~\eqref{eq:REN}.
\end{seclem}
\begin{proof}
    Recall that~$w^*(x,u)$ is the unique solution to~\eqref{eq:w}, and~$w^*(x,u) = \Phi (v^*(x,u))$ as shown in~\eqref{eq2:v}. Namely, for~$(v, v') = (v^*(x,u),v^*(x',u))$, we have~$(w, w') = (\Phi (v), \Phi (v')) = (w^*(x,u),w^*(x',u))$. Thus, it follows that
    \begin{align}\label{pf1:gcon-err-sr}
        &x^+ + x'^+ + d 
        \nonumber\\
        &\overset{\eqref{eq:REN},\eqref{eq:REN-ax-sr}}{=} 
        \begin{bmatrix} A &  B^w & B^u \end{bmatrix}
        \begin{bmatrix} x + x' \\ w^*(x,u) + w^*(x',u) \\ 2 u \end{bmatrix}.
    \end{align}
    Compute    
    \begin{align*}
        &| x^+ + x'^+|_X^2 + 2 (x^+ + x'^+)^\top X d 
            - \ell_X^2 |x + x'|_X^2 -  4 |u|^2
        \\
        &\le | x^+ + x'^+ + d|_X^2 - \ell_X^2 |x + x'|_X^2 -  4 |u|^2 
        \\
        &
        \overset{\eqref{pf1:gcon-err-sr}}{=} 
        \left|\begin{bmatrix} A & B^w & B^u \end{bmatrix}
        \begin{bmatrix} x + x' \\ w^*(x,u) + w^*(x',u) \\ 2 u \end{bmatrix}\right|_X^2
        \\
        &\qquad - 
        \left|\begin{bmatrix}
            x + x' \\ w^*(x,u) + w^*(x',u) \\ 2 u
        \end{bmatrix}\right|_{\diag(\ell_X^2 X, \0_{q \times q}, \I_m)}^2
        \\
        &\overset{\eqref{eq:gcon-odd}}{\le} 
        - 
        \left|N^u
        \begin{bmatrix}
            x + x' \\ w^*(x,u) + w^*(x',u) \\ 2 u
        \end{bmatrix}\right|_{\overline{M}(\lambda_X)}^2 
        \overset{\eqref{eq:con-mlp-odd}}{\le} 0.
    \end{align*}
    Therefore, we obtain~\eqref{eq:gcon-err-sr}.
\end{proof}

\begin{seclem}[State-Reduction Error Analysis by GIOG]\label{lem:gob-err-sr}
    Under Assumption~\ref{asm:mlp}, suppose that the REN~\eqref{eq:REN} is well-posed and admits a GIOG~$Y \succ \0_{n \times n}$ with multiplier~$\lambda_Y \in \bR_{\ge 0}^q$ and factor~$\ell_Y \in [0, 1]$. Then, for the auxiliary system~\eqref{eq:REN-ax-sr}, we have
    \begin{align}\label{eq:gob-err-sr}
        |y-y'|^2 
        &\le 
        \ell_Y^2 |x - x'|_Y^2 
        \nonumber\\
        &\qquad
        - |x^+ - x'^+|_Y^2 + 2 ( x^+ - x'^+)^\top Y d
    \end{align}
    for all~$x, x', d \in \bR^n$ and~$u \in \bR^m$, where~$x$ and~$y$ denote the state and output of the REN~\eqref{eq:REN}, respectively.
\end{seclem}
\begin{proof}
    Compute
    \begin{align*}
        &\begin{bmatrix} x^+ - (x'^+ + d) \\ y - y' \end{bmatrix} 
        \nonumber\\
        &\overset{\eqref{eq:REN},\eqref{eq:REN-ax-sr}}{=} 
        \begin{bmatrix} 
            A &  B^w \\ 
             C^y & D^{y,w}
        \end{bmatrix}
        \begin{bmatrix} x - x' \\ w^*(x,u) - w^*(x',u) \end{bmatrix}.
    \end{align*}
    Also, we have
    \begin{align*}
        &|x^+ - x'^+|_Y^2 - 2 ( x^+ - x'^+)^\top Y d - \ell_Y^2 |x - x'|_Y^2 + |y-y'|^2 \\
        &\le |x^+ - (x'^+ + d)|_Y^2 - \ell_Y^2 |x - x'|_Y^2 + |y-y'|^2.
    \end{align*}
    Thus, in a similar manner as the proof of Lemma~\ref{lem:gcon-err-sr}, one can show that~\eqref{eq:gob} implies~\eqref{eq:gob-err-sr}.
\end{proof}

Now, we are ready to provide the proof of Theorem~\ref{thm:err-sr}.

\begin{proof}[Proof of Theorem~\ref{thm:err-sr}]
    Select~$x(0)=x'(0)=\0_n$. From~$\ell_X, \ell_Y \in [0, 1]$, recursively applying~\eqref{eq:gcon-err-sr} and~\eqref{eq:gob-err-sr} forward in time yields
    \begin{align}
        &2 \sum_{k=0}^t( x(k+1) + x'(k+1))^\top X d (k) 
        \le 4 \sum_{k=0}^t|u(k)|^2, 
        \label{pf1:err-sr}
     \end{align}
     and
     \begin{align}
        &\sum_{k=0}^t |y(k)-y'(k)|^2 
        \nonumber\\
        &\quad \le 2 \sum_{k=0}^t ( x(k+1) - x'(k+1))^\top Y d (k).
        \label{pf2:err-sr}
    \end{align}

    We consider reducing the state component(s) corresponding to~$\sigma_g$.
    Let~$s=g-1$, i.e.,~$n-r=i_g$. Also, select~$d$ as in~\eqref{eq:d}. Then, we have~$x'_b(k) = \0_{n-r}$ and thus~$y'(k) = y_{\rm sr}(k)$ for all~$k \in \bZ_{\ge 0}$. Moreover, from~$X = \I_n$ and~$Y = \Sigma$, we obtain
    \begin{align}\label{pf3:err-sr}
        &\sum_{k=0}^t ( x(k+1) - x'(k+1))^\top Y d (k) \nonumber\\
        &=\sum_{k=0}^t
        \begin{bmatrix}
            x_a(k+1) - x'_a(k+1) \\ x_b(k+1) - x'_b(k+1)
        \end{bmatrix}^\top
        \nonumber\\
        &\quad \qquad \times
        \Sigma 
        \begin{bmatrix} 
            \0_r \\ A_{b,a} x'_a(k) + A_b x'_b(k) + B^w_b w'(k) + B^u_b u(k) 
        \end{bmatrix}
        \nonumber\\
        &= 
        \sigma_g^2 \sum_{k=0}^t 
            (x_b(k+1) - x'_b(k+1))^\top 
            \nonumber\\
            &\qquad \qquad \times
            (A_{b,a} x'_a(k) + A_b x'_b(k) + B^w_b w'(k) + B^u_b u(k))
        \nonumber\\
        &\overset{x'_b = \0_{n-r}}{=} 
        \sigma_g^2 \sum_{k=0}^t (x_b(k+1) + x'_b(k+1))^\top 
         \nonumber\\
            &\qquad \qquad \times
            (A_{b,a} x'_a(k) + A_b x'_b(k) + B^w_b w'(k) + B^u_b u(k)) 
        \nonumber\\
        &= \sigma_g^2 \sum_{k=0}^t
        \begin{bmatrix}
            x_a(k+1) + x'_a(k+1) \\ x_b(k+1) + x'_b(k+1)
        \end{bmatrix}^\top 
        \nonumber\\
            &\qquad \qquad \times
        \begin{bmatrix} 
            \0_r \\ A_{b,a} x'_a(k) + A_b x'_b(k) + B^w_b w'(k) + B^u_b u(k) 
        \end{bmatrix} \nonumber\\        
        &= \sigma_g^2 \sum_{k=0}^t( x(k+1) + x'(k+1))^\top X d (k).
    \end{align}
    Combining~\eqref{pf1:err-sr} multiplied by~$\sigma_g^2$, \eqref{pf2:err-sr} with~$y'(k) = y_{\rm sr}(k)$, and~\eqref{pf3:err-sr} leads to
    \begin{align*}
        &\sum_{k=0}^t |y(k)-y_{\rm sr}(k)|^2  
        \\
        &\overset{\eqref{pf2:err-sr}}{\le}  2 \sum_{k=0}^t ( x(k+1) - x'(k+1))^\top Y d (k) 
        \\
        &\overset{\eqref{pf3:err-sr}}{=} 2 \sigma_g^2 \sum_{k=0}^t( x(k+1) + x'(k+1))^\top X d (k)
        \\
        &\overset{\eqref{pf1:err-sr}}{\le} 4 \sigma_g^2 \sum_{k=0}^t |u(k)|^2.
    \end{align*}
    From Theorem~\ref{thm:GIG-sr}, state reduction preserves the odd IGICG with multiplier~$\lambda_X$ and GIOG with multiplier~$\lambda_Y$. Moreover, from~$X_a = \I_r$ and~$Y_a = \diag(\sigma_1^2 \I_{i_1},\dots,\sigma_{g-1}^2 \I_{i_{g-1}})$, the reduced coordinates are again generalized incrementally balanced, i.e.,~\eqref{eq:gbal} holds for~$T = \I_r$. Thus, we can repeat this procedure. Taking the square root and applying the triangle inequality lead to~\eqref{eq:err-sr}. 
\end{proof}


\subsection{Proof of Corollary~\ref{cor:err-sr-bias}}\label{pf:err-sr-bias}
Select~$x(0) = x'(0) = \0_n$. Recursively using~\eqref{eq:gcon-err-sr} and~\eqref{eq:gob-err-sr} with~$\ell_X$ and~$\ell_Y$ replaced by~$\ell$, we have
\begin{align*}
    &2 \sum_{k=0}^t \ell^{2(t-k)} (x(k+1) + x'(k+1))^\top X d(k) \\
    &\le 4 \sum_{k=0}^t \ell^{2(t-k)} |\bar u (k)|^2,
\end{align*}
and
\begin{align*}
    &\sum_{k=0}^t \ell^{2(t-k)} |y(k) - y'(k)|^2 \\
    &\le 2 \sum_{k=0}^t \ell^{2(t-k)} (x(k+1) - x'(k+1))^\top Y d(k).
\end{align*}
Thus, similarly to the proof of Theorem~\ref{thm:err-sr}, we obtain
\begin{align*}
    \|y(k) - y_{\rm sr}(k)\|_{\ell, [0,t]}
    \le 2 \sum_{j=s+1}^g \sigma_j \| \bar u \|_{\ell, [0,t]}.
\end{align*}
From the definition of~$\bar u = [\begin{matrix} u^\top & 1 \end{matrix}]^\top$, the triangle inequality yields~\eqref{eq:err-sr-bias}. 
\qed


\section{Proofs of Results in Section~\ref{sec:ar}}
\subsection{Proof of Theorem~\ref{thm:wp-ar}}\label{pf:wp-ar}

    Let~$w_\alpha \in \bR^\kappa \setminus\{\0_\kappa\}$ and~$w_\beta = \0_{q -\kappa}$, i.e., $w_i = 0$, $i = \kappa + 1, \dots, q$. Multiplying~\eqref{eq:wp} by~$w^\top$ from left and~$w$ from right leads to
    \begin{align*}
        0 &\overset{\eqref{eq:wp}}{>}
        \left|\begin{bmatrix} D^{v,w} w \\ w \end{bmatrix}\right|_{M(\lambda)}^2
        \\
        &\overset{\eqref{eq:M}}{=} \sum_{i=1}^q \lambda_i
        \left|\begin{bmatrix} (D^{v,w} w)_i \\ w_i \end{bmatrix}\right|_{M_i}^2
        \\
        &\overset{w_\beta = \0_{q -\kappa}}{=} 
        \sum_{i=1}^\kappa \lambda_i
        \left|\begin{bmatrix} (D^{v,w} w)_i \\ w_i \end{bmatrix}\right|_{M_i}^2
        \\
        &\qquad \qquad 
        + \sum_{i=\kappa +1}^q \lambda_i M_{i,(1,1)} (D^{v,w} w)_i^2
        \\
        &\overset{M_{i,(1,1)} \ge 0}{\ge}
        \sum_{i=1}^\kappa \lambda_i
        \left|\begin{bmatrix} (D^{v,w} w)_i \\ w_i \end{bmatrix}\right|_{M_i}^2
        \overset{\eqref{eq:mat-ar},\eqref{eq:M-ar}}{=}
        \left|\begin{bmatrix} D_\alpha^{v,w} w_\alpha \\ w_\alpha \end{bmatrix}\right|_{M_{\rm ar} (\lambda_{\rm ar})}^2.
    \end{align*}
    Since~$w_\alpha \in \bR^\kappa \setminus\{\0_\kappa\}$ is arbitrary, we have~\eqref{eq:wp-ard}. 
    
    The rest follows from Theorem~\ref{thm:wp}.
    \qed


\subsection{Proof of Theorem~\ref{thm:GIG-ar}}\label{pf:GIG-ar}
     Define
    \begin{align*}
        L_{\rm ar}^u &:= 
        \diag\left( \I_n, 
        \begin{bmatrix}
            \I_\kappa \\ \0_{(q-\kappa) \times \kappa}
        \end{bmatrix}, 
        \I_m  \right), 
        \\
        L_{\rm ar}^y &:= 
        \diag\left( \I_n, 
        \begin{bmatrix}
            \I_\kappa \\ \0_{(q-\kappa) \times \kappa}
        \end{bmatrix} \right).
    \end{align*}
    Following a similar procedure as the proof of Theorem~\ref{thm:wp-ar}, one can show
    \begin{align}\label{pf1:GIG-ar}
        {L_{\rm ar}^u}^\top {N^u}^\top M(\lambda_X) N^u L_{\rm ar}^u
        \succeq {N_{\rm ar}^u}^\top M_{\rm ar} (\lambda_{X,{\rm ar}}) N_{\rm ar}^u.
    \end{align}
    Therefore, multiplying~\eqref{eq:gcon} by~${L_{\rm ar}^u}^\top$ from left and~$L_{\rm ar}^u$
    from right leads to
    \begin{align*}
        &\begin{bmatrix} A & B^w_\alpha & B^u \end{bmatrix}^\top
        X 
        \begin{bmatrix} A & B^w_\alpha & B^u \end{bmatrix}
        - \diag(\ell_X^2 X, \0_{\kappa \times \kappa}, \I_m)
        \\
        &\overset{\eqref{eq:gcon}}{\preceq}
        - {L_{\rm ar}^u}^\top {N^u}^\top M(\lambda_X) N^u L_{\rm ar}^u
        \overset{\eqref{pf1:GIG-ar}}{\preceq}
        - {N_{\rm ar}^u}^\top M_{\rm ar} (\lambda_{X,{\rm ar}}) N_{\rm ar}^u.
    \end{align*}
    Thus, $X$ is an IGICG with multiplier~$\lambda_{X,{\rm ar}}$ and factor~$\ell_X$.

    Similarly, multiplying~\eqref{eq:gob} by~${L_{\rm ar}^y}^\top$ from left and~$L_{\rm ar}^y$
    from right concludes that~$Y$ is a GIOG with multiplier~$\lambda_{Y,{\rm ar}}$ and factor~$\ell_Y$.
    \qed


\subsection{Proof of Theorem~\ref{thm:err-ar}}\label{pf:err-ar}
For the sake of error analysis, we introduce the following auxiliary system:
\begin{align}\label{eq:REN-ax-ar}
    \left\{\begin{aligned}
        \begin{bmatrix}
            x'^+ \\ v' \\ y'
        \end{bmatrix}
        &=
        \begin{bmatrix}
            A & B^w & B^u \\
            C^v & D^{v,w} & D^{v,u} \\
            C^y & D^{y,w} & D^{y,u}
        \end{bmatrix}
        \begin{bmatrix}
            x' \\ w' \\ u
        \end{bmatrix}
        -
        \begin{bmatrix}
            \0_n \\ \mu \\ \0_p
        \end{bmatrix}\\
        w' &= \Phi (v'),
    \end{aligned}\right.
\end{align}
where the input~$u$ is the same as that for~\eqref{eq:REN}. Differently from~\eqref{eq:REN-ax-sr}, the auxiliary input~$\mu \in \bR^q$ enters into~$v'$. The additional external input~$\mu \in \bR^q$ is selected so as to be consistent with activation reduction when the activation-reduced REN~\eqref{eq:REN-ar} is well-posed. 

If the activation-reduced REN is well-posed, and if we select
\begin{align}\label{eq:mu}
    \mu =
     \begin{bmatrix}
        \mu_\alpha \\
        \mu_\beta
    \end{bmatrix}
    =
    \begin{bmatrix}
        \0_\kappa \\
        C^v_\beta x' + D^{v,w}_{\beta,\alpha} w'_\alpha + D^{v,u}_\beta u
    \end{bmatrix},
\end{align}
then we have~$w'_\alpha = \Phi_{\rm ar} (v'_\alpha)$ and~$w'_\beta =\0_{q-\kappa}$. In fact, using the unique solution~$w_{\rm ar}^*(x,u)$ to~\eqref{eq:w-ar}, take
\begin{align}\label{eq:w-ax-ar}
    w' := \begin{bmatrix} w'_\alpha \\ w'_\beta \end{bmatrix}
        = \begin{bmatrix} w_{\rm ar}^*(x',u) \\ \0_{q-\kappa} \end{bmatrix}.
\end{align}
Recalling the decomposition~\eqref{eq:mat-ar}, substituting~\eqref{eq:mu} and~\eqref{eq:w-ax-ar} into~\eqref{eq:REN-ax-ar} gives
\begin{subequations}
    \begin{align}
        v'_\alpha
        &= C^v_\alpha x' + D^{v,w}_\alpha w_{\rm ar}^*(x',u) + D^{v,u}_\alpha u
        \overset{\eqref{eq:v-ar}}{=} v_{\rm ar}^*(x',u),
        \label{eq1:v-ax-ar}\\
        v'_\beta &= \0_{q-\kappa}.
        \label{eq2:v-ax-ar}
    \end{align}
\end{subequations}
Consequently, we have
\begin{align*}
    \Phi_{\rm ar} (v'_\alpha) 
    &\overset{\eqref{eq1:v-ax-ar}}{=} \Phi_{\rm ar} (v_{\rm ar}^*(x',u)) 
    \overset{\eqref{eq2:v-ar}}{=} w_{\rm ar}^*(x',u) 
    \overset{\eqref{eq:w-ax-ar}}{=} w'_\alpha,
    \\
    \Phi_\beta (v'_\beta) 
    &\overset{\eqref{eq2:v-ax-ar}}{=} 
    \Phi_\beta (\0_{q-\kappa})
    =
    \0_{q-\kappa} \overset{\eqref{eq:w-ax-ar}}{=} 
    w'_\beta.
\end{align*}
Therefore, substituting~$w'_\beta = \0_{q-\kappa}$ back into the remaining equations of~\eqref{eq:REN-ax-ar} shows that they are exactly those of the activation-reduced REN~\eqref{eq:REN-ar}. Namely, we have~$y'(k) = y_{\rm ar}(k)$ for all~$k \in \bZ_{\ge 0}$ and~$u:\bZ_{\ge 0} \to \bR^m$, provided~$x'(0)=x_{\rm ar}(0)$.

Since~$v'_i = 0$ and~$w'_i = 0$ for~$i = \kappa+1,\dots,q$, the
auxiliary input~$\mu$ enters the multiplier constraints only through the
discarded channels. To quantify this, define
\begin{align}\label{eq:the}
    \theta_i^\pm (\lambda_i; M_i)
    := \lambda_i
    \bigl(M_{i,(1,1)} ( 2 v^*_i(x,u) \mu_i \pm \mu_i^2)
    \qquad
    \nonumber\\
    + 2 M_{i,(1,2)} \mu_i w^*_i(x,u)\bigr),
    \;
    \\
    \quad
    i=\kappa + 1,\dots,q,
    \nonumber
\end{align}
where~$v^*(x,u)$ and~$w^*(x,u)$ are those of the REN~\eqref{eq:REN}, and~$\mu$ is given by~\eqref{eq:mu}.

Similarly to state reduction, we show the following two auxiliary lemmas.

\begin{seclem}[Activation Reduction Error Analysis by IGICG]\label{lem:gcon-err-ar}
    Under Assumption~\ref{asm:mlp-odd}, suppose that the REN~\eqref{eq:REN} is well-posed and admits an odd IGICG~$X \succ \0_{n \times n}$ with multiplier~$\lambda_X \in \bR_{\ge 0}^q$ and factor~$\ell_X \in [0, 1]$, and the activation-reduced REN~\eqref{eq:REN-ar} is well-posed. Then, for the auxiliary system~\eqref{eq:REN-ax-ar} with~$\mu$ in~\eqref{eq:mu}, we have
    \begin{align}\label{eq:gcon-err-ar}
        | x^+ + x'^+ |_X^2 &- \ell_X^2 | x + x' |_X^2
        \nonumber\\
            &+ \sum_{i=\kappa + 1}^q \theta_i^+ (\lambda_{X,i}; \overline{M}_i)
        \le 4 |u|^2
    \end{align}
    for all~$x, x' \in \bR^n$ and~$u \in \bR^m$, where~$x$ denotes the state of the REN~\eqref{eq:REN}.
\end{seclem}

\begin{proof}
    Denote~$\zeta^u \in \bR^{n+q+m}$ by
    \begin{align}\label{pf1:gcon-err-ar}
        \zeta^u :=
        \begin{bmatrix} x + x' \\ w^*(x,u) + w' \\ 2u \end{bmatrix}.
    \end{align}
    Recall that~$w^*(x,u)$ is the unique solution to~\eqref{eq:w}, and~$w^*(x,u) = \Phi (v^*(x,u))$ as shown in~\eqref{eq2:v}. Namely, for~$v = v^*(x,u)$, we have~$w = \Phi (v) = w^*(x,u)$. Then, we have
    \begin{align}\label{pf2:gcon-err-ar}
        x^+ + x'^+
        \overset{\eqref{eq:REN},\eqref{eq:REN-ax-ar},\eqref{pf1:gcon-err-ar}}{=} 
        \begin{bmatrix} A & B^w & B^u \end{bmatrix} \zeta^u,
    \end{align}
    and
    \begin{align}\label{pf3:gcon-err-ar}
        N^u \zeta^u 
        &\overset{\eqref{eq:Nu}}{=}
        \begin{bmatrix}
            C^v & D^{v,w} & D^{v,u}\\ 
            \0_{q \times n} & \I_q & \0_{q \times m} 
        \end{bmatrix} \zeta^u
        \nonumber\\
        &\overset{\eqref{eq1:v},\eqref{eq:REN-ax-ar},\eqref{pf1:gcon-err-ar}}{=}
        \begin{bmatrix} v^*(x,u) + v' + \mu \\  w^*(x,u) + w' \end{bmatrix}.
    \end{align}
    Using~$\mu_i = 0$ for~$i = 1,\dots,\kappa$ and~$v'_i = w'_i = 0$
    for~$i = \kappa+1,\dots,q$ gives
    \begin{align}\label{pf4:gcon-err-ar}
        &{\zeta^u}^\top {N^u}^\top \overline{M}(\lambda_X) N^u \zeta^u
        \nonumber\\
        &\overset{\eqref{eq:M}, \eqref{eq:the}, \eqref{pf3:gcon-err-ar}}{=}
        \left|\begin{bmatrix} v^*(x,u) + v' \\ w^*(x,u) + w' \end{bmatrix}\right|_{\overline{M}(\lambda_X)}^2
        + \sum_{i=\kappa + 1}^q \theta_i^+ (\lambda_{X,i}; \overline{M}_i)
        \nonumber\\
        &\overset{\eqref{eq:con-mlp-odd}}{\ge}
        \sum_{i=\kappa + 1}^q \theta_i^+ (\lambda_{X,i}; \overline{M}_i),
    \end{align}
    where we recall~\eqref{eq2:v} and~$w' = \Phi(v')$ by~\eqref{eq:REN-ax-ar}. Consequently,
    \begin{align*}
        &| x^+ + x'^+ |_X^2 - \ell_X^2 | x + x' |_X^2 - 4 |u|^2
        \\
        &\overset{\eqref{pf1:gcon-err-ar},\eqref{pf2:gcon-err-ar}}{=}
        |\begin{bmatrix} A & B^w & B^u \end{bmatrix} \zeta^u|_X^2
        - |\zeta^u|_{\diag(\ell_X^2 X, \0_{q \times q}, \I_m)}^2
        \\
        &\overset{\eqref{eq:gcon-odd}}{\le}
        - |N^u \zeta^u|_{\overline{M}(\lambda_X)}^2
        \overset{\eqref{pf4:gcon-err-ar}}{\le}
        - \sum_{i=\kappa + 1}^q \theta_i^+ (\lambda_{X,i}; \overline{M}_i).
    \end{align*}
    Therefore, we obtain~\eqref{eq:gcon-err-ar}.
\end{proof}

\begin{seclem}[Activation Reduction Error Analysis by GIOG]\label{lem:gob-err-ar}
    Under Assumption~\ref{asm:mlp}, suppose that the REN~\eqref{eq:REN} is well-posed and admits a GIOG~$Y \succ \0_{n \times n}$ with multiplier~$\lambda_Y \in \bR_{\ge 0}^q$ and factor~$\ell_Y \in [0, 1]$, and the activation-reduced REN~\eqref{eq:REN-ar} is well-posed. Then, for the auxiliary system~\eqref{eq:REN-ax-ar} with~$\mu$ in~\eqref{eq:mu}, we have
    \begin{align}\label{eq:gob-err-ar}
        |y - y'|^2
        &\le \ell_Y^2 |x - x'|_Y^2 - |x^+ - x'^+|_Y^2
        \nonumber\\
        &\qquad
        + \sum_{i=\kappa + 1}^q \theta_i^- (\lambda_{Y,i}; M_i)
    \end{align}
    for all~$x, x' \in \bR^n$ and~$u \in \bR^m$, where~$x$ and~$y$ denote the state and output of the REN~\eqref{eq:REN}, respectively.
\end{seclem}

\begin{proof}
    Denote~$\zeta^y \in \bR^{n+q}$ by 
    \begin{align}\label{pf1:gob-err-ar}
        \zeta^y := 
        \begin{bmatrix} x-x' \\ w^*(x,u)-w' \end{bmatrix}.
    \end{align}
    Then, we have
    \begin{align*}
        \begin{bmatrix} x^+ - x'^+ \\ y - y'\end{bmatrix}
        \overset{\eqref{eq:REN},\eqref{eq:REN-ax-ar},\eqref{pf1:gob-err-ar}}{=}
        \begin{bmatrix} 
            A & B^w \\
            C^y & D^{y,w}
        \end{bmatrix}
        \zeta^y,
    \end{align*}
    and
    \begin{align*}
        N^y \zeta^y 
        \overset{\eqref{eq:Ny}}{=}
         \begin{bmatrix}
            C^v & D^{v,w} \\ 
            \0_{q \times n} & \I_q 
        \end{bmatrix} \zeta^y
        \overset{\eqref{eq1:v},\eqref{eq:REN-ax-ar},\eqref{pf1:gob-err-ar}}{=}
        \begin{bmatrix} v^*(x,u) - v' - \mu \\ w^*(x,u) - w' \end{bmatrix}.
    \end{align*}
    Analogously to~\eqref{pf4:gcon-err-ar}, we obtain
    \begin{align*}
        | N^y \zeta^y |_{M(\lambda_Y)}^2
        \ge - \sum_{i=\kappa + 1}^q \theta_i^- (\lambda_{Y,i}; M_i).
    \end{align*}
    Thus, in a similar manner as the proof of Lemma~\ref{lem:gcon-err-ar}, one can show that~\eqref{eq:gob} implies~\eqref{eq:gob-err-ar}.
\end{proof}

Now, we are ready to provide the proof of Theorem~\ref{thm:err-ar}.

\begin{proof}[Proof of Theorem~\ref{thm:err-ar}]
    First, \eqref{eq:the} with item~\ref{item4:err-ar} gives
    \begin{align}\label{pf1:err-ar}
        \theta_i^- (\lambda_{Y,i}; M_i)
        &= 2 \lambda_{Y,i} M_{i,(1,2)} \mu_i w^*_i(x,u)
        \nonumber\\
        &= \frac{\lambda_{Y,i} M_{i,(1,2)}}{\lambda_{X,i} \overline{M}_{i,(1,2)}}
            (2 \lambda_{X,i} \overline{M}_{i,(1,2)} \mu_i w^*_i(x,u))
        \nonumber\\
        &= \frac{\lambda_{Y,i} M_{i,(1,2)}}{\lambda_{X,i} \overline{M}_{i,(1,2)}}
            \theta_i^+ (\lambda_{X,i}; \overline{M}_i), 
        \\
        &\qquad \qquad  \qquad 
        \forall i = \kappa + 1, \dots, q.
        \nonumber
    \end{align}

    We consider removing only~$\varphi_q$, and let~$\kappa = q-1$. From item~\ref{item1:err-ar} and Theorem~\ref{thm:wp-ar}, the activation-reduced REN is well-posed. Select~$\mu$ as in~\eqref{eq:mu}. It follows that
    \begin{align*}
        |y - y'|^2
        &\overset{\eqref{eq:gob-err-ar}}{\le} \ell_Y^2 |x - x'|_Y^2 - |x^+ - x'^+|_Y^2
            + \theta_q^- (\lambda_{Y,q}; M_q) 
        \\
        &\overset{\eqref{pf1:err-ar}}{=} \ell_Y^2 |x - x'|_Y^2 - |x^+ - x'^+|_Y^2
        \nonumber\\
        &\qquad
            + \frac{\lambda_{Y,q} M_{q,(1,2)}}{\lambda_{X,q} \overline{M}_{q,(1,2)}}
            \theta_q^+ (\lambda_{X,q}; \overline{M}_q)
        \\
        &\overset{\eqref{eq:gcon-err-ar}}{\le} \ell_Y^2 |x - x'|_Y^2 - |x^+ - x'^+|_Y^2
            + 4 \frac{\lambda_{Y,q} M_{q,(1,2)}}{\lambda_{X,q} \overline{M}_{q,(1,2)}} |u|^2
        \nonumber\\
        &\qquad
            + \frac{\lambda_{Y,q} M_{q,(1,2)}}{\lambda_{X,q} \overline{M}_{q,(1,2)}}
            ( \ell_X^2 | x + x' |_X^2 - | x^+ + x'^+ |_X^2).
    \end{align*}
    From~$\ell_X, \ell_Y \in [0,1]$ and~$x(0) = x'(0) = \0_n$, repeatedly using this forward in time yields
    \begin{align*}
        \sum_{k=0}^t |y(k) - y'(k)|^2
        \le 4 \frac{\lambda_{Y,q} M_{q,(1,2)}}{\lambda_{X,q} \overline{M}_{q,(1,2)}}
            \sum_{k=0}^t |u(k)|^2,
        \quad \forall t \in \bZ_{\ge 0}.
    \end{align*}
    Moreover,~$y'(k) = y_{\rm ar}(k)$ for all~$k \in \bZ_{\ge 0}$ and~$u:\bZ_{\ge 0} \to \bR^m$.
    By Theorem~\ref{thm:GIG-ar} and item~\ref{item4:err-ar}, $X$ and~$Y$ remain the odd IGICG and GIOG for the reduced multipliers, respectively. Therefore, we can repeat this procedure. Taking the square root and applying the triangle inequality lead to~\eqref{eq:err-ar}.
\end{proof}


\bibliographystyle{IEEEtran}
\bibliography{ref}

\end{document}